\documentclass[11pt]{article}

\usepackage[
    a4paper,
    left=1in,
    right=1in,
    top=0.85in,
    bottom=1in
]{geometry}

\usepackage{amsmath,amssymb}
\usepackage{mathtools}
\usepackage{graphicx}
\usepackage{cite}
\usepackage[hidelinks]{hyperref}
\usepackage{cleveref}
\usepackage{booktabs}
\usepackage{mathrsfs}
\usepackage{graphicx}
\usepackage{subcaption}
\usepackage{hyperref}
\usepackage{xcolor}
\usepackage{cancel}
\usepackage{mdframed}
\usepackage{caption}
\usepackage{tikz}
\numberwithin{equation}{section}

\allowdisplaybreaks

\def\Tr{{\rm Tr}}

\def\det{{\rm det}}
\def\ie{{\it i.e. }}
\def\Mx{M_{\rm ext}}

\def\a{\alpha}\def\b{\beta}\def\d{\delta}\def\e{\epsilon}\def\z{\zeta}
\def\th{\theta}\def\l{\lambda}\def\n{\nu}
\def\s{\sigma}
\def\D{\Delta}\def\O{\Omega}

\def\CL{{\cal L}}
\def\CM{{\cal M}}\def\CN{{\cal N}}\def\CO{{\cal O}}
\def\CQ{{\cal Q}}\def\CS{{\cal S}}
\def\CW{{\cal W}}

\def\BC{{\mathbb C}}

\def\BZ{{\mathbb Z}}

\def\tta{{\mathtt a}}\def\ttc{{\mathtt c}}\def\tts{{\mathtt s}}
\def\pd{\partial}

\newcommand{\preprintnumbers}{%
}

\title{On the Weak Gravity Conjecture in AdS$_5$/CFT$_4$}

\author{%
Sunjin Choi\textsuperscript{1}\enspace and\enspace
Byoungyoon Park\textsuperscript{2}
}

\newcommand{\affiliations}{%
\textsuperscript{1}Kavli Institute for the Physics and Mathematics of the Universe (WPI),\\
The University of Tokyo Institutes for Advanced Study, The University of Tokyo,\\
Kashiwa, Chiba 277-8583, Japan
\\[0.65em]
\textsuperscript{2}Department of Physics and Astronomy \& Center for Theoretical Physics, Seoul National University,\\
1 Gwanak-ro, Gwanak-gu, Seoul 08826, Republic of Korea
}

\newcommand{\authoremails}{%
\href{mailto:sunjin.choi@ipmu.jp}{\texttt{sunjin.choi@ipmu.jp}},
\quad
\href{mailto:pby9707@snu.ac.kr}{\texttt{pby9707@snu.ac.kr}}
}

\date{}

\makeatletter
\def\@maketitle{%
    \null
    \vspace*{-2.7em}

    \begin{flushright}
        {\small \preprintnumbers\par}
    \end{flushright}

    \vspace{2.6cm}

    \begin{center}
        {\LARGE\bfseries \@title\par}

        \vspace{1.2cm}

        {\large \@author\par}

        \vspace{0.8cm}

        {\small \affiliations\par}

        \vspace{0.7cm}

        {\small \authoremails\par}
    \end{center}

    \vspace{1.2cm}
}
\makeatother

\renewenvironment{abstract}{%
    \begin{center}
        {\bfseries Abstract\par}
        \vspace{1em}
        \begin{minipage}{0.845\textwidth}
            \normalsize
            \hyphenpenalty=1000\relax
}{%
        \end{minipage}
    \end{center}
}

\begin{document}

\hypersetup{pageanchor=false}

\maketitle
\thispagestyle{empty}

\begin{abstract}
We study the Weak Gravity Conjecture (WGC) in AdS$_5$/CFT$_4$, focusing on its implications for multi-charge systems.
We analyze matter-coupled gauged supergravity theories that admit embeddings in string/M-theory, including $U(1)^3$-gauged supergravity.
The extremality region of multi-charge black holes in charge-to-mass space is generally nonspherical and is given by the convex hull of its BPS and anti-BPS faces.
Remarkably, this determines the extremality bound even for non-BPS black holes.
Based on these results, we propose two universal constraints on four-dimensional $\mathcal N=1$ holographic SCFTs that admit a large $N$ limit in which a weakly coupled Einstein gravity dual emerges.
The first imposes an inequality among 't Hooft anomaly coefficients, while the second bounds the flavor-to-R-charge ratios of scalar chiral primaries in terms of these coefficients.
We also discuss whether these constraints can be extended to finite $N$.
\end{abstract}

\clearpage
\hypersetup{pageanchor=true}
\pagenumbering{arabic}

\tableofcontents

\section{Introduction and summary}

The Weak Gravity Conjecture (WGC) states that gravity is the weakest
force in any consistent theory of quantum gravity~\cite{Arkani-Hamed:2006emk,Harlow:2022ich}.
It requires the existence of a sufficiently light charged particle
so that extremal black holes can decay.
In this sense, the WGC uses smooth semiclassical black hole
geometries to constrain the discrete spectrum of quantum
gravity.

In theories with several Abelian gauge fields, the WGC is naturally
formulated in terms of charge-to-mass vectors.
Such theories commonly arise in string/M-theory compactifications,
where gauge fields originate from higher-dimensional form fields,
branes, or isometries of the internal space.
A single species of charged particle, however light, is
insufficient to ensure the decay of extremal black holes
in every charge direction.
This leads to the convex hull condition, which requires that
the convex hull of the charge-to-mass vectors of charged particles
contain the black hole extremality region~\cite{Arkani-Hamed:2006emk,Cheung:2014vva,Harlow:2022ich}.

In asymptotically AdS spacetimes, the WGC can be translated
into a constraint on the spectrum of charged operators
in the dual CFT through holography.
The masses and gauge charges of bulk particles are mapped
to the scaling dimensions and global charges of local operators
in the dual CFT, respectively~\cite{Maldacena:1997re,Gubser:1998bc,Witten:1998qj}.
Moreover, the gravitational and gauge couplings in the bulk
are encoded in the two-point functions of the stress tensor
and conserved currents in the CFT.
It is therefore natural to ask how the WGC can be
formulated entirely in terms of intrinsic CFT data.

Several formulations of the holographic WGC have been proposed
in the context of AdS$_5$/CFT$_4$.
\cite{Nakayama:2015hga} translated the
extremality bound of charged black holes in AdS$_5$ into an
upper bound on the dimension-to-charge ratio of a charged
operator in the dual CFT, determined by the conformal central
charge $\ttc$ and the flavor central charge $k_F$.
Motivated by the supersymmetric Cardy formula,
\cite{Cho:2023koe} proposed a modification of this
bound by replacing $\ttc$ with the combination $3\ttc-2\tta$.
Interestingly, the modified bound was conjectured to hold
universally for non-R flavor symmetries of four-dimensional
$\mathcal N=1$ SCFTs, even in the absence of a weakly coupled
Einstein gravity dual.
This conjecture was subsequently tested in a large class
of SCFTs with simple gauge groups and was found to hold
even at finite $N$~\cite{Cho:2025xod}.

In this paper, we ask whether the WGC imposes stronger
constraints on the charged spectrum of holographic SCFTs.
Here, we refer to an SCFT as holographic if it admits
a large $N$ limit in which a weakly coupled Einstein
gravity dual with a single massless graviton emerges.

To address this question, we study the extremality region
of static black holes carrying multiple electric charges
in five-dimensional $\mathcal N=2$ matter-coupled
gauged supergravity.
We focus on theories that arise as consistent truncations
of string/M-theory compactifications.
Remarkably, we find that the extremality bound for non-BPS
black holes is completely determined by the BPS and anti-BPS
faces of the extremality region.
More precisely, the entire extremality region is given by
the convex hull of these two faces and is generally nonspherical.

We first demonstrate this in $U(1)^3$-gauged
supergravity, also known as the STU model, obtained from
type IIB string theory on AdS$_5\times S^5/\BZ_\nu$.
Using the explicit three-charge black hole solution,
we show that the outermost extremality bound is attained
in the small black hole limit and takes the form of a
regular octahedron circumscribing the unit sphere.
Two opposite faces of the octahedron correspond to the BPS
and anti-BPS bounds, while the remaining six faces correspond
to non-BPS extremal black holes.
We also investigate how four-derivative corrections modify
the extremality bound in this model.

We then extend our analysis to more general consistent
truncations that retain all massless Cartan gauge fields
in AdS$_5$.
Exploiting the underlying Jordan algebra structure of
the vector multiplet couplings, together with the attractor
mechanism, we determine the extremality bound without
requiring explicit asymptotically AdS$_5$ black hole solutions.
We show that the resulting extremality region contains
the unit ball and is entirely generated by its BPS and
anti-BPS faces.
Consequently, although the convex hull condition involves
non-BPS extremal black holes, it can be formulated solely
in terms of the spectrum of BPS states and their charge
conjugates.

These results allow us to characterize the extremality
region entirely in terms of intrinsic data of the dual SCFT.
The key observation is that the extremality region and
the Chern--Simons couplings of the bulk gauge fields
are governed by a single cubic polynomial.
Through the AdS/CFT correspondence, these couplings encode
the cubic 't Hooft anomalies of the dual SCFT.
Motivated by this connection, we propose two universal
constraints on four-dimensional $\mathcal N=1$ holographic
SCFTs in the large $N$ limit, irrespective of whether
their gravity duals admit the consistent truncations
considered above.

Let $R$ denote the superconformal R-charge
and $F$ any nonzero real linear combination of the Cartan
charges of the flavor symmetry.
We denote the conformal central charges by $\tta$ and $\ttc$,
and the flavor central charge by
$k_F=-3\operatorname{Tr}(RF^2)$.

Our first conjecture is that the cubic flavor anomaly
satisfies the inequality
\begin{equation}
    \boxed{
    24(3\ttc-2\tta)\left(\operatorname{Tr}F^3\right)^2
    \leq k_F^3\ .}
    \label{eq:intro-anomaly}
\end{equation}
Equivalently, the cubic equation
\begin{equation}
    \lambda^3-\frac{9}{32(3\ttc-2\tta)}
    \left(k_F\lambda+\operatorname{Tr}F^3\right)=0
    \label{eq:intro-cubic}
\end{equation}
has three real roots, which we denote by
$\lambda_1(F)\leq\lambda_2(F)\leq\lambda_3(F)$.
Our second conjecture is that there exist gauge-invariant
scalar chiral primaries $\mathcal O_-$ and $\mathcal O_+$
whose flavor-to-R-charge ratios satisfy
\begin{equation}
    \boxed{
    \frac{F(\mathcal O_-)}{R(\mathcal O_-)}
    \leq\lambda_1(F)\ ,
    \qquad
    \frac{F(\mathcal O_+)}{R(\mathcal O_+)}
    \geq\lambda_3(F)\ .}
    \label{eq:intro-spectrum}
\end{equation}
Both conjectures are understood to hold at leading order
in the large $N$ limit, uniformly over all flavor directions.
The operators $\mathcal O_\pm$ may depend on the choice
of $F$, and their scaling dimensions need not remain
finite in the large $N$ limit.

Since scalar chiral primaries satisfy 
\begin{equation}
\Delta=\frac32 R\ ,
\end{equation}
the second conjecture directly constrains their
charge-to-dimension ratios.
The two conjectures play complementary roles in the
CFT formulation of the convex hull condition.
The first ensures that the 't Hooft anomaly coefficients
define a convex region in the space of charge-to-dimension
ratios, including both R- and flavor charges.
This region plays the role of the black hole extremality
region in the bulk.
The second requires that the convex hull of the
charge-to-dimension vectors of scalar chiral and anti-chiral
primaries contain this region.

Our conjectures imply a stronger constraint on the spectrum
of charged operators than that proposed in~\cite{Cho:2023koe}.
In particular, \eqref{eq:intro-cubic} and
\eqref{eq:intro-spectrum} imply the existence of a scalar
chiral primary $\mathcal O$ satisfying
\begin{equation}
    \frac{\Delta_{\mathcal O}^2}{F(\mathcal O)^2}
    \leq\frac{8(3\ttc-2\tta)}{k_F}\,.
    \label{eq:intro-stronger}
\end{equation}
The corresponding upper bound in~\cite{Cho:2023koe}
is $12(3\ttc-2\tta)/k_F$.
These stronger constraints may be regarded as signatures
of the emergence of a weakly coupled Einstein gravity dual
in AdS$_5$ at large $N$.
Indeed, we show that four-dimensional $\mathcal N=1$
$SO(N)$ SQCD in a suitable Veneziano limit satisfies
the conjecture of~\cite{Cho:2023koe} but violates
\eqref{eq:intro-stronger}.

On the other hand, we verify our conjectures in several
holographic theories.
A particularly nontrivial example is the Klebanov--Witten
theory~\cite{Klebanov:1998hh}, which is dual to type IIB
string theory on AdS$_5\times T^{1,1}$.
This theory lies beyond the Jordan algebra framework
considered in our gravity analysis.
Remarkably, four chiral baryons of scaling dimension
$\Delta=3N/4$ suffice to establish the second conjecture.
Moreover, both constraints hold exactly at finite $N$
in this theory.

This observation naturally raises the question of whether our
conjectures admit a universal extension to finite $N$.
We find that simply evaluating the bounds with the exact
finite $N$ anomaly coefficients fails in general.
In particular, the first conjecture is violated at finite $N$
in four-dimensional $\mathcal N=2$ circular quiver gauge
theories with gauge group $SU(N)^K$.
In an $\mathcal N=1$ orientifold of the $F_0$ quiver,
we show that the first conjecture holds at finite $N$,
whereas the second is violated.
It remains an interesting open question whether universal
corrections to our large $N$ constraints can be determined
entirely from intrinsic CFT data.

The rest of this paper is organized as follows.
In Sec.~\ref{sec:wgcreview}, we review the WGC and its
holographic formulation.
In Sec.~\ref{sec:modZnu}, we analyze the convex hull condition
in the STU model and investigate the effects of
higher-derivative corrections.
In Sec.~\ref{sec:wgcinads}, we extend our analysis to more general gauged
supergravities obtained by consistent truncation.
We then formulate our large $N$ conjectures for holographic
SCFTs and discuss their possible extension to finite $N$.
The two appendices supplement the analysis of
Sec.~\ref{sec:modZnu}.
Appendix~\ref{app:anomalycoefficients} collects the anomaly
coefficients of the dual orbifold quiver gauge theories,
while Appendix~\ref{app:expansioncoefficients} presents the
small-charge expansions of the extremality bound and
electrostatic potentials.

\section{Review of the Weak Gravity Conjecture} \label{sec:wgcreview}

In this section, we review the Weak Gravity Conjecture (WGC), including its standard formulation, generalizations, and holographic extensions. We also discuss higher-derivative corrections to the extremality bound and how they can be computed.

\subsection{Weak Gravity Conjecture and extremality bound} \label{ssec:wgcbasic}

The WGC asserts that gauge forces cannot be parametrically weaker than gravity in a consistent theory of quantum gravity~\cite{Arkani-Hamed:2006emk,Harlow:2022ich}. 
In asymptotically flat Einstein--Maxwell theory with
a single $U(1)$ gauge field, this requires a charged
state for which the gauge repulsion between two identical
copies is at least as strong as their gravitational
attraction.
These two forces balance each other in the extremal limit of an electrically charged black hole, thereby defining an extremality bound on the charge-to-mass ratio.
The WGC thus requires the existence of a charged state that is superextremal with respect to this bound.%
\footnote{In the presence of long-range scalar forces, superextremality and self-repulsiveness need not be equivalent~\cite{Palti_2017,Heidenreich_2019}. Throughout this paper, we adopt the formulation of the WGC based on black hole extremality.}

The existence of such a superextremal particle opens a kinematically allowed decay channel for an extremal black hole. For example, in four-dimensional Einstein--Maxwell theory, the extremality bound of the Reissner--Nordström (RN) black hole is
\begin{equation}
    M_{\rm ext}(Q) = Q\,,
\end{equation}
in a proper normalization. If there exists a particle with mass $m$ and charge $q$ satisfying
\begin{equation} \label{eq:4dRNextbound}
    \frac{q}{m} \geq \frac{Q}{M_{\rm ext}} = 1\,,
\end{equation}
an extremal black hole can emit such a particle, leaving behind a subextremal black hole when the inequality is strict.%
\footnote{The saturation of the inequality corresponds to marginal decay: the emitted particle carries no kinetic energy at infinity, while the remnant black hole remains extremal. Such saturation occurs naturally for BPS states in supersymmetric theories~\cite{Arkani-Hamed:2006emk}.}
More generally, when the extremal mass of a black hole is a nonlinear function of its electric charge, $M_{\rm ext} = M_{\rm ext}(Q)$, the kinematic condition for particle emission generalizes \eqref{eq:4dRNextbound} to
\begin{equation} \begin{gathered}
    M_{\rm ext}(Q)-m \geq M_{\rm ext}(Q-q) \simeq M_{\rm ext}(Q) - q \frac{\pd M_{\rm ext}}{\pd Q}\,, \\
    \left( \frac{\pd M_{\rm ext}}{\pd Q} \right) \frac{q}{m} \geq 1\,,
\end{gathered} \end{equation}
where we have assumed that the emitted charge is sufficiently small compared to the black hole charge.
To ensure that every extremal black hole can decay, the charge-to-mass ratio of the particle must satisfy the most stringent emission bound, determined by the infimum of $\pd M_{\rm ext}/\pd Q$.
Such a decay can proceed via Schwinger pair production even at vanishing Hawking temperature~\cite{Gibbons:1975kk,Johnson_2020}.

\subsection{Convex hull condition} \label{ssec:convexhull}

A semiclassical theory of gravity arising from a compactification
of string/M-theory naturally accommodates multiple Abelian gauge
fields associated with isometries of the internal manifold or
obtained through the dimensional reduction of higher-form gauge
fields. It is therefore natural to consider the WGC in theories with multiple $U(1)$ gauge fields.
In such cases, imposing the WGC separately for each $U(1)$ factor is insufficient, and the appropriate generalization is given by the convex hull condition~\cite{Cheung:2014vva}.

Let us again consider four-dimensional Einstein--Maxwell theory, but now with $N$ Abelian gauge fields.
The extremality bound of multi-charge RN black holes is given by a unit sphere in the charge-to-mass ratio space,
\begin{equation}
    \sum_{I=1}^N \left(\frac{Q_I}{M_{\rm ext}}\right)^2 = 1\,,
\end{equation}
where $Q_I$ is the electric charge associated with the $I$-th gauge field $A^I$. The spherical form of the extremality bound follows from the $SO(N)$ symmetry that rotates the gauge fields into one another.

\begin{figure}[h!]
    \centering
    \includegraphics[width=0.8\linewidth]{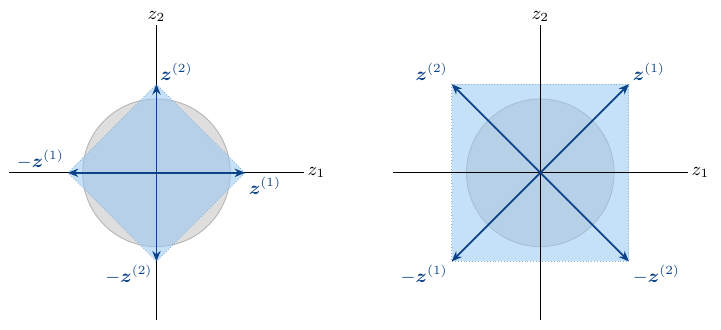}
    \caption{Illustration of the convex hull condition for four-dimensional RN black holes with two $U(1)$ gauge fields. The boundary of the gray unit disk represents the black hole extremality bound, and the superscript $(i)$ of $\boldsymbol{z}^{(i)}$ labels the particle species in the spectrum.
(Left) Each species is superextremal along its corresponding $U(1)$ direction, but the convex hull spanned by the charge-to-mass ratio vectors does not contain the entire disk. The convex hull condition, and hence the WGC, is violated.
(Right) The convex hull condition is satisfied, allowing extremal black holes with arbitrary charge directions to decay into particles.}
    \label{fig:convexhull}
\end{figure}

At first sight, the WGC seems to require that, for each $U(1)$ factor, there exists a particle with mass $m$ and $U(1)^N$ charges $(q_1,\cdots,q_N)$ whose charge-to-mass ratio vector $z_I \equiv q_I/m$ is superextremal along the corresponding charge direction,
\begin{equation}
    |z_I| = \left| \frac{q_I}{m} \right| \geq 1\,.
\end{equation}
However, this condition is not sufficient. Consider an extremal RN black hole with mass $M_{\rm ext}=Q$ and charges $Q_I=Q\,n_I$, where $n_I$ is a unit vector in the charge space. To allow extremal black holes with arbitrary charge directions $n_I$ to decay entirely into particle states, there must exist a single- or multiparticle state whose charge-to-mass ratio vector $z_I=z\,n_I$ is superextremal along that direction,
\begin{equation}
    z \geq 1\,.
\end{equation}
The charge-to-mass ratio vector of a multiparticle state is a convex combination of those of its constituent particles. Their convex hull therefore must contain the region enclosed by the black hole extremality bound, which in this case is the unit ball, as illustrated in Fig.~\ref{fig:convexhull}.

\paragraph{Particle emission condition}
In \cite{Cheung:2014vva}, the convex hull condition was motivated by a kinematic argument requiring that a final multiparticle state carrying the same total charges as the initial black hole have a total mass smaller than that of the black hole. This argument is particularly straightforward for RN black holes in four-dimensional flat spacetime, whose extremality bound is independent of the black hole mass. More generally, the extremal mass need not be a homogeneous function of degree one in the charges, $M_{\rm ext} = M_{\rm ext}(Q_1,\cdots,Q_N)$~\cite{Heidenreich_2019}, in which case the extremality bound itself may depend on the black hole mass. The kinematic condition for an extremal black hole to emit a single- or multiparticle state, rather than to decay completely, is then given by
\begin{equation} \label{eq:localconvexhull}
    \frac{\pd \Mx}{\pd Q_I} z_I \geq 1\,,
\end{equation}
where $z_I$ is the charge-to-mass ratio vector of the emitted state, and we have assumed that the emitted charges are sufficiently small compared to those of the black hole.

In the absence of any explicit scale other than the Newton constant,
scaling symmetry~\cite{Cremmer_1997,LeDiffon_2008} implies that, for
static black holes in asymptotically flat spacetime, the extremal
mass $\Mx$ is a homogeneous function of degree one in the electric
charges $Q_I$, namely, $\Mx(\l Q_I) = \l \Mx(Q_I)$.
Consequently, the extremality bound in the charge-to-mass ratio
space $Q_I/\Mx$ is scale invariant.
Furthermore,
Euler's theorem for homogeneous functions gives
\begin{equation}
    Q_I \frac{\pd \Mx}{\pd Q_I} = \Mx\,.
\end{equation}
Thus, the convex hull condition is equivalent to imposing the particle emission condition \eqref{eq:localconvexhull} with the charge vector of the emitted state aligned with that of each extremal black hole.

This statement holds for a broad class of conventional two-derivative theories of gravity, including Einstein--Maxwell theory and ungauged supergravity.
However, the homogeneity of the extremal mass can be spoiled by additional dimensionful parameters, such as those introduced by scalar potentials or higher-derivative corrections~\cite{Kats:2006xp}.

\subsection{Weak Gravity Conjecture in AdS} \label{ssec:wgcadscft}

So far, our discussion has focused mainly on the WGC in asymptotically flat spacetimes. We now consider how these arguments extend to asymptotically AdS spacetimes.
For AdS gravity admitting an embedding into string/M-theory, holography also allows us to formulate and test the WGC directly in the dual CFT.

\subsubsection{Convex hull condition revisited} \label{sssec:AdSconvexhull}
Unlike in flat spacetime, the presence of an explicit length
scale $l$ in AdS generally breaks the homogeneous scaling of
the extremal mass with respect to the charges, rendering the
extremality bound dependent on the size of the black hole.
Moreover, while particles emitted by a black hole can escape
to infinity in flat spacetime, they remain confined in AdS.
Consequently, even when particle emission is kinematically
allowed, an extremal black hole in AdS need not decay
completely into particles.
A concrete example is provided by charged superradiance
in type IIB string theory on AdS$_5\times S^5$.
Near-extremal charged black holes are unstable to
superradiant emission of charged particles~\cite{Bhattacharyya:2010yg,Markeviciute:2016ivy}.
Recently, dual dressed black holes (DDBHs), consisting of
a charged black hole core surrounded by large dual giant
gravitons (D3-branes), were proposed as endpoints of this
instability~\cite{Choi:2024xnv,Choi:2025lck}.

Nevertheless, the convex hull condition can still be applied
to asymptotically AdS black holes.
At $T=0$, the first law of black hole thermodynamics gives
$d\Mx=\Phi^I_{\rm ext}(Q_J)\,dQ_I$, where $\Phi^I_{\rm ext}$ is the electrostatic potential
of the extremal black hole.
Along a fixed ray in charge space, the mass-to-charge ratio
therefore varies as
\begin{equation} \label{eq:alongaray}
    \frac{d}{dQ}\left( \frac{\Mx}{Q} \right)
    = \frac{1}{Q^2}\left(\Phi^I_{\rm ext}Q_I-\Mx\right)\,,
\end{equation}
where $Q_I=Q\,n_I$, with $n_I$ a fixed unit vector in charge
space.
The sign of \eqref{eq:alongaray} follows directly from the
Smarr relation for static asymptotically AdS black holes in two-derivative gravity, which
at zero temperature reads
\begin{equation} \label{eq:smarratzeroT}
    \Phi^I_{\rm ext} Q_I - \Mx
    = -\frac{\Lambda V}{4\pi G_N(D-3)} > 0\,,
\end{equation}
where $V$ is the thermodynamic volume, which is positive for the black holes under consideration~\cite{Kastor:2009wy,Cvetic:2010jb}, $\Lambda=-(D-1)(D-2)/(2l^2)$, and $D$ is the dimension of spacetime.
Hence, $\Mx/Q$ increases monotonically along each ray.

Two conclusions follow from this observation.
First, the outermost extremality bound of AdS black holes is reached in the small black hole limit $\Mx\to0$,%
\footnote{Here, a small black hole refers to one whose horizon radius is much smaller than the AdS radius but still sufficiently larger than the EFT cutoff length.}
where the effects of the AdS curvature become negligible and the flat-space extremality bound is recovered at the two-derivative level. 
It therefore suffices to impose the convex hull condition with respect to this outermost bound.
Second, once imposed with respect to this bound, the convex hull condition implies the local particle emission condition \eqref{eq:localconvexhull} for extremal black holes of any size.
Since the convex hull contains the origin and the extremality bound moves inward along every ray as the charges increase, for any extremal black hole with charges $Q_I=Q\,n_I$ there exists a single- or multiparticle state with $z_I=z\,n_I$ satisfying $z\geq Q/\Mx$. Together with
\eqref{eq:smarratzeroT}, this gives
\begin{equation}
    \Phi_n\geq\frac{\Mx}{Q}\,
    \quad\Rightarrow\quad \Phi_n z \geq \frac{\Mx}{Q}z \geq 1\,,
\end{equation}
where $\Phi_n(Q)=n_I\,\Phi^I_{\rm ext}(Q_J)$ is the electrostatic potential projected along this direction.
Thus, for AdS black holes satisfying the above conditions, the convex hull condition imposed with respect to the outermost extremality bound provides a sufficient condition for the WGC in the sense of local particle emission.

\subsubsection{Holographic WGC} \label{sssec:holographicwgc}

Particle states charged under gauge fields in AdS correspond
to operators charged under the corresponding global symmetries
in the dual CFT~\cite{Maldacena:1997re,Gubser:1998bc,Witten:1998qj},
with the bulk energy in units of $l^{-1}$ identified
with the scaling dimension of the dual operator.
The WGC in AdS, \ie the requirement that superextremal charged
states exist in the bulk, can thus be translated into a
constraint on the spectrum of charged operators in the
boundary CFT.

Nakayama and Nomura~\cite{Nakayama:2015hga} addressed this
question by requiring that extremal RN black holes in AdS$_5$
be able to decay, as in flat spacetime, and using the
holographic dictionary relating the gauge coupling and
Newton's constant in AdS$_5$ to the central charges associated
with the conserved current and the stress tensor in CFT$_4$.
In terms of the central charge $\ttc$ and the flavor central
charge $k_F$~\cite{Cho:2023koe}, the resulting bound requires
the dual CFT to contain an operator $\CO$ whose scaling
dimension $\D$ and charge $q$ satisfy
\begin{equation} \label{eq:NNWGC}
    \frac{\D^2}{q^2}\biggr|_\CO \le \frac{12\ttc}{k_F}\,.
\end{equation}
This Nakayama--Nomura (NN) WGC has been tested in a large
class of $4d$ $\CN=1$ SCFTs.
Although violations of the NN WGC in the chiral ring are
known~\cite{Nakayama:2015hga,Cho:2023koe}, the bound is
satisfied even by highly exotic theories without a weakly
coupled gravity dual~\cite{Agarwal:2019crm,Agarwal:2020pol}.
This motivates the question of whether a suitable modification
of the NN WGC holds in \emph{every} CFT.

Motivated by the Cardy-like limit of the superconformal index,
\cite{Cho:2023koe} proposed a modified bound
for any $4d$ $\CN=1$ SCFT with a $U(1)$ \emph{non-R} flavor
symmetry $F$, replacing $\ttc$ with $3\ttc-2\tta$ in
\eqref{eq:NNWGC}:
\begin{equation} \label{eq:modWGC}
    \frac{\D^2}{q^2}\biggr|_{\CO}
    \leq \frac{12(3\ttc-2\tta)}{k_F}\,,
\end{equation}
where $k_F=-3\operatorname{Tr}(RF^2)$ is the flavor
central charge.
The modified bound is satisfied in all the examples
tested in~\cite{Cho:2023koe,Cho:2025xod}, including
those in which no chiral operator satisfies the NN bound.
For multiple $U(1)$ flavor symmetries,
\eqref{eq:modWGC} generalizes to a convex hull condition.

\subsection{Higher-derivative corrections and the WGC} \label{ssec:hdreview}

In a semiclassical theory of gravity, the two-derivative Lagrangian can be supplemented by higher-derivative terms,
\begin{align}
    \CL = \CL_{2\pd} + \a \CL_{4\pd}+\cdots,
\end{align}
where $\a$ is the expansion parameter corresponding to the four-derivative coupling constant with dimensions of length squared. Expanding the extremality bound in $\a$ gives~\cite{Kats:2006xp}
\begin{equation}
    \Mx(Q_I) = \Mx^{(0)}(Q_I) + \a \Mx^{(1)}(Q_I) + \cdots,
\end{equation}
where the superscript $(n)$ denotes the coefficient of $\a^n$. Note that the correction to the extremal mass is defined at fixed physical charges \cite{Goon:2019faz,Cremonini2019}. At fixed temperature and electrostatic potentials, both the mass and the charges may receive corrections.

The connection to the WGC is particularly transparent in
four-dimensional asymptotically flat Einstein--Maxwell theory.
For black holes much larger than the EFT cutoff length, the
leading four-derivative correction to the extremality bound
takes the form~\cite{Kats:2006xp,Jones:2019nev}
\begin{equation}
    \frac{\a \Mx^{(1)}(Q)}{\Mx^{(0)}(Q)} = -\frac{\gamma}{Q^2}\,, \quad
    \frac{|Q|}{\Mx(Q)} = 1+\frac{\gamma}{Q^2}+\cdots\,,
\end{equation}
where $\gamma$ is a combination of four-derivative couplings
linear in $\a$.
For $\gamma>0$, smaller extremal black holes have larger
charge-to-mass ratios, which makes it kinematically possible
for a larger extremal black hole to fragment into smaller ones,
thereby realizing the mild WGC~\cite{Kats:2006xp,Cheung:2018cwt}.

In general, Goon and Penco~\cite{Goon:2019faz} related the shift in the extremal mass at fixed charges to the entropy shift at fixed $(M,Q_I)$. In terms of the first-order coefficients, the relation reads
\begin{equation} \label{eq:shiftofSandM}
    \Mx^{(1)}(Q_I) = -\lim_{M\to\Mx^{(0)}(Q_I)^+}
    T^{(0)}(M,Q_I)\,\CS^{(1)}(M,Q_I)\,,
\end{equation}
where the limit is taken along the uncorrected near-extremal family.
Thus, a positive entropy shift in the near-extremal regime implies a negative shift of the extremal mass.

For thermodynamically stable black holes, Cheung, Liu and Remmen~\cite{Cheung:2018cwt} argued that the entropy shift is positive when the dominant corrections arise from integrating out massive fields at tree level. However, this assumption need not hold in the holographic orbifold model in Sec.~\ref{sec:modZnu}. In the supersymmetric effective action of \cite{Cassani:2024tvk}, the Chern--Simons couplings encode the 't Hooft anomalies of the dual SCFT. The subleading contributions to these couplings are expected to arise at one loop in the bulk via the parity anomaly. In particular, a bulk one-loop calculation reproduces the $\CO(N^0)$ contribution to $\ttc-\tta$~\cite{Ardehali:2013gra,Ardehali:2013xya}. The tree-level argument thus leaves the sign of the mass shift in this model undetermined.

At first order in $\a$, these corrections can be obtained
without explicitly constructing the corrected black hole solution.
Reall and Santos~\cite{ReallSantos_2019} showed that, at fixed
thermodynamic potentials, the first-order correction to the Euclidean
on-shell action can be computed by evaluating the higher-derivative
terms on the uncorrected solution.
The corrections to the fields do not contribute at this order,
since the bulk variation of the two-derivative action vanishes
by the leading-order equations of motion, while the
boundary variation vanishes under the appropriate boundary
conditions at fixed thermodynamic potentials.
With the collection of all fields, the Lagrangian density, and the Euclidean on-shell action denoted by $\Psi$, $\CL$, and $I_E$, respectively, their perturbative expansions can be written schematically as
\begin{equation} \label{eq:reallsantosvalid}
\begin{gathered}
    \Psi = \Psi^{(0)} + \a \Psi^{(1)} + \CO(\a^2),
    \quad \CL = \CL^{(0)} + \a \CL^{(1)} + \CO(\a^2), \\
    I_E[\Psi] = I_E^{(0)}[\Psi^{(0)}] + \a\, I_E^{(1)}[\Psi^{(0)}]
        + \a \underbrace{
        \left(\left.\frac{\pd}{\pd\a} I_E^{(0)}[\Psi^{(0)} + \a \Psi^{(1)}]\right|_{\a=0}\right)
        }_{=\,0} + \CO(\a^2)\,.
\end{gathered}
\end{equation}
The entropy, charges and mass follow from the Gibbs free energy $G=TI_E$ through standard thermodynamic relations~\cite{Goon:2019faz}
\begin{equation} \label{eq:Gibbs}
    \CS = - \left( \frac{\pd G}{\pd T} \right)_{\Phi^I}\,, \qquad
    Q_I = - \left( \frac{\pd G}{\pd \Phi^I} \right)_{T,\Phi^{J\neq I}}\,, \qquad
    M = G + T \CS + \Phi^I Q_I\,.
\end{equation}
To obtain the extremal mass at fixed physical charges,
we consider the Helmholtz free energy
$G+\Phi^I Q_I=M-T\CS$.
At fixed $T$ and $Q_I$, the terms proportional to the
first-order shifts in $\Phi^I$ cancel between the two
terms on the left-hand side by \eqref{eq:Gibbs}.
Taking the zero-temperature limit at fixed charges
then gives~\cite{Goon:2019faz,Cremonini2019}
\begin{equation}\label{eq:MextfromG}
    \Mx^{(1)}(Q_I) = \lim_{T\to0^+} G^{(1)}\!\left(T,\Phi^I_{(0)}(T,Q_J)\right),
\end{equation}
where $\Phi^I_{(0)}(T,Q_J)$ are the zeroth-order electrostatic potentials at temperature $T$ and physical charges $Q_J$.

In the asymptotically flat example above, $\Mx^{(0)}/Q$ is constant, so the leading higher-derivative correction determines how $\Mx/Q$ varies with $Q$.
In AdS, however, a negative shift in the extremal mass is not necessary for $\Mx/Q$ to increase with $Q$.
To see this, \eqref{eq:alongaray} can be rewritten in terms of the Gibbs free energy at extremality as
\begin{equation}\label{eq:rayGext}
    \frac{d}{dQ}\left(\frac{\Mx}{Q}\right)
    = -\frac{G_{\rm ext}(Q_I)}{Q^2}\,, \quad
    G_{\rm ext}(Q_I) \equiv \Mx(Q_I)-\Phi^I_{\rm ext}Q_I\,,
\end{equation}
where $G_{\rm ext}(Q_I)$ denotes the full Gibbs free energy evaluated at the corrected extremal potentials corresponding to the fixed physical charges.
As discussed in Sec.~\ref{sssec:AdSconvexhull}, the two-derivative Smarr relation implies $G_{\rm ext}^{(0)}(Q_I)<0$ for the asymptotically AdS black holes under consideration.
As long as the corrections to $G_{\rm ext}(Q_I)$ are small compared with $|G_{\rm ext}^{(0)}(Q_I)|$, $\Mx/Q$ remains an increasing function of $Q$, irrespective of the sign of the extremal mass shift.

\section{Weak Gravity Conjecture in AdS$_5 \times S^5/\BZ_\nu$} \label{sec:modZnu}

In this section, we investigate the extremality bound of the general
static, asymptotically AdS$_5$ black hole solution carrying
three independent electric charges in $5d$ $\CN=2$ gauged
supergravity~\cite{Behrndt_1999} as a testing ground for the
holographic WGC. Closed-form solutions for charged AdS$_5$
black holes in consistent truncations of string/M-theory
are rather scarce. To the best of our knowledge, the known
solutions of this type are largely restricted to the solution
of \cite{Behrndt_1999} and its rotating
generalizations~\cite{CLP_2004,CCLP_2005,Mei_2007,Wu_2011}.

These solutions belong to $5d$ $\CN=2$ gauged
supergravity coupled to two vector multiplets, commonly
referred to as $U(1)^3$-gauged supergravity or the STU model.
The theory can be obtained from a consistent truncation
of type IIB supergravity compactified on
$S^5$~\cite{Cvetic_1999} or its orbifold quotient
$S^5/\BZ_\n$~\cite{Kachru_1998,Lawrence_1998}.
For the orbifold theories, we restrict ourselves to
odd $\n\geq3$, as discussed in App.~\ref{app:anomalycoefficients}.
The three $U(1)$ gauge fields $A^I$ are associated with the
$U(1)^3$ Cartan subgroup of the $SO(6)$ isometry group of
$S^5$, which survives the $\BZ_\n$ orbifold action.%
\footnote{The $\BZ_\n$ orbifold action is generated by
${\rm diag}(e^{2\pi i/\n},e^{2\pi i/\n},e^{-4\pi i/\n})$
in $SU(3)\subset SU(4)\simeq {\rm Spin}(6)$, as in
\cite{Cassani:2024tvk}.}
Through their uplift to type IIB supergravity, these black
holes admit a holographic dual description in $\CN=4$ SYM
for the $S^5$ compactification, or in an $\CN=1$ quiver
gauge theory for the $S^5/\BZ_\n$ compactification.
The latter describes the worldvolume theory of D3-branes
probing the orbifold singularity
$\BC^3/\BZ_\n$~\cite{Douglas_1996,Douglas_1997}.

\subsection{STU black holes and their thermodynamics} \label{ssec:2der}

In this subsection, we summarize the three-charge black hole
solution of the STU model and its thermodynamics, closely following 
\cite{Cassani:2024tvk} and specializing to the non-rotating case.

The bosonic bulk action of the STU model in $5d$ $\CN=2$
gauged supergravity is given by %
\footnote{Our convention for the Levi-Civita tensor is
$\varepsilon_{01234}=\sqrt{-g}$.}
\begin{equation} \label{eq:STUbulk2d}
\begin{aligned}
    S_{\rm bulk} = \frac{1}{16\pi G_N} \int_\CM d^5 x \sqrt{-g} \,
    \bigg[ & R_g + \frac{4}{l^2} \sum_{I=1}^3 (X^I)^{-1}
    - \frac12 \sum_{I=1}^3 (X^I)^{-2} (\partial X^I)^2
    - \frac14 \sum_{I=1}^3 (X^I)^{-2} F^I_{\mu\nu} F^{I\,\mu\nu} \\
    & - \frac{1}{24} \varepsilon^{\mu\nu\rho\s\l}
    |\epsilon_{IJK}| F^I_{\mu\nu} F^J_{\rho\s} A^K_\l \bigg]\,.
\end{aligned}
\end{equation}
The scalars $X^I$ are subject to the constraint $X^1X^2X^3=1$,
leaving two independent scalar degrees of freedom associated
with the two vector multiplets.
The boundary action consists of the Gibbons--Hawking term and local counterterms.
The former ensures a well-posed variational principle under Dirichlet boundary conditions, while the latter cancel the divergences of the on-shell action.
At the two-derivative level, the relevant boundary terms are
\begin{subequations} \label{eq:STUbdry2d}
\begin{align}
    S_{\rm GH} = \frac{1}{8\pi G_N} &\int_{\pd\CM} d^4x \sqrt{-h}\,K, \\
    S_{\rm ct} = \frac{1}{16\pi G_N} &\int_{\pd\CM} d^4x \sqrt{-h}\,
    (\CW + \Xi\, R_h)\,,
\end{align}
\end{subequations}
where
\begin{equation}
    \CW = -\frac{6}{l} \bar{X}_I X^I
    = -\frac{2}{l}\sum_{I=1}^3 X^I\,, \qquad
    \Xi = -\frac{l}{2} \bar{X}^I X_I
    = -\frac{l}{6}\sum_{I=1}^3 (X^I)^{-1}\,.
\end{equation}
The scalars take the vacuum values $\bar{X}^I=1$
in AdS$_5$, and the lower-index scalars are defined by
$X_I = C_{IJK} X^J X^K$. For the STU model,
$C_{IJK}=\frac{1}{6}|\e_{IJK}|$, so that
$X_I=1/(3X^I)$ and $\bar{X}_I=1/3$.
The induced metric on the asymptotic boundary is denoted
by $h_{ij}$, with Ricci scalar $R_h$ and trace of the
extrinsic curvature $K=h^{ij}K_{ij}$.

The static, electrically charged, asymptotically AdS$_5$
black hole solution of \eqref{eq:STUbulk2d} takes the
form~\cite{Cvetic2005:rotbhgauged}
\begin{equation} \label{eq:2dersol}
\begin{gathered}
    ds^2 = H^{1/3}(r) \left[
    -\frac{f(r)}{H(r)}\,dt^2 + \frac{dr^2}{f(r)}
    + r^2d\O_3^2 \right], \\
    A^I = \big(\Phi^I(r) - \Phi^I(r_h)\big)\,dt\,, \quad
    \Phi^I(r) = \frac{q_I\sqrt{(q_I^2+\mu)}}{r^2 H_I(r)}\,, \quad
    X^I = \frac{H^{1/3}(r)}{H_I(r)}\,, \\
    f(r) = 1 - \frac{\mu}{r^2} + \frac{r^2}{l^2} H(r)\,, \quad
    H(r) = H_1(r)H_2(r)H_3(r)\,, \quad
    H_I(r) = 1+\frac{q_I^2}{r^2}\,,
\end{gathered}
\end{equation}
where $d\O_3^2 = d\th^2 + \sin^2\th d\phi^2
+ \cos^2\th d\psi^2$ is the metric on the unit three-sphere,
with $\th\in[0,\pi/2]$ and $\phi,\psi\in[0,2\pi)$,
and $q_I$ and $\mu>0$ are the charge and mass parameters,
respectively.
The outer horizon radius $r_h$ is the largest positive root of $f(r)$.
The gauge potentials in \eqref{eq:2dersol} are chosen to
vanish at the horizon, ensuring their regularity upon
Euclidean continuation.
Solving the horizon equation $f(r_h)=0$ for $\mu$, we take
$(r_h,q_I)$ as the independent parameters of the black hole
solution. Henceforth, we set the AdS$_5$ radius $l=1$.
The thermodynamic potentials of the non-extremal black hole
are the Hawking temperature $T_h=1/\b_h$ and the electrostatic
potentials $\Phi^I \coloneqq \Phi^I(r_h)$.
The inverse temperature $\b_h$ is determined by requiring
regularity of the Euclidean solution at the horizon,
\begin{equation}
    \b_h = \frac{4\pi\sqrt{H(r_h)}}{f'(r_h)}\,.
\end{equation}
The mass and electric charges~\cite{Cvetic2005:rotbhgauged},
together with the Bekenstein--Hawking entropy, are given by
\begin{equation} \label{eq:MQS}
\begin{aligned}
    M = \frac{\pi}{4G_N} \left( q_1^2 + q_2^2 + q_3^2 + \frac{3}{2}\mu \right), \quad
    Q_I = \frac{\pi}{4G_N}q_I \sqrt{(q_I^2 + \mu)}\,, \quad
    \CS = \frac{\pi^2}{2G_N}\, r_h^3 \sqrt{H(r_h)} \,.
\end{aligned}
\end{equation}

Evaluating the Euclidean on-shell action with the AdS vacuum contribution subtracted,
\begin{equation} \label{eq:totalonshellaction}
    I_E = I_{\rm bulk} + I_{\rm GH} + I_{\rm ct} - I_{\rm AdS}\,,
\end{equation}
where the vacuum contribution is obtained by holographic
renormalization~\cite{Cassani_2019} as
\begin{equation}
    I_{\rm AdS} = \b_h E_{\rm AdS}\,, \quad
    E_{\rm AdS} = \frac{3\pi}{32G_N}\,,
\end{equation}
one finds that the quantum statistical relation (QSR) holds:
\begin{equation} \label{eq:QSR}
    G = T_h I_E = M - T_h \CS - \Phi^I Q_I\,.
\end{equation}

\subsection{Convex hull condition and the holographic WGC} \label{ssec:CHCandholoWGC}

The extremal limit of the black hole is reached as $T_h\to0$,
\ie $f'(r_h)=0$ for a regular horizon.
Together with the horizon equation $f(r_h)=0$,
this condition determines the extremal horizon radius
$r_{\rm ext}$ and the corresponding mass parameter
$\mu_{\rm ext}$ in terms of the charge parameters $q_I$:
\begin{gather}
    2r_{\rm ext}^6 + (1+q_1^2+q_2^2+q_3^2)r_{\rm ext}^4
    - q_1^2 q_2^2 q_3^2 = 0\,, \label{eq:extremalr} \\
    \mu_{\rm ext} = (q_1^2q_2^2+q_2^2q_3^2+q_3^2q_1^2)
    + 2(1+q_1^2+q_2^2+q_3^2)r_{\rm ext}^2
    + 3r_{\rm ext}^4\,. \label{eq:extremalmu}
\end{gather}
Note that \eqref{eq:extremalr} admits a unique positive root for $r_{\rm ext}^2$ provided that all three charge parameters are nonzero.
Substituting $\mu=\mu_{\rm ext}$ into \eqref{eq:MQS} yields
the extremal mass $\Mx$ and the electric charges $Q_I$ as
functions of $q_I$.
Eliminating $q_I$ then gives $\Mx$ as a function of $Q_I$.
Within this family, charged black holes exist only for
$M\geq\Mx(Q_I)$.
At fixed $M$, the equation $M=\Mx(Q_I)$ defines
the extremality surface in charge space.

We now identify the outermost extremality bound with respect
to which the convex hull condition should be imposed.
For $q_I \geq 0$, \eqref{eq:MQS} implies
\begin{equation}
    \Mx - \sum_I Q_I
    = \frac{\pi}{4G_N}
    \sum_I \left(
        q_I^2+\frac{\mu_{\rm ext}}{2}
        -q_I\sqrt{(q_I^2+\mu_{\rm ext})}
    \right)
    \geq 0\,,
    \label{eq:STUmassinequality}
\end{equation}
where the inequality follows from
$q_I\sqrt{(q_I^2+\mu_{\rm ext})} \leq q_I^2+\mu_{\rm ext}/2$.
Thus, all fixed-mass extremality surfaces in the positive
octant of the charge-to-mass ratio space lie within the
region $\sum_I Q_I/\Mx\leq1$.
To determine whether this bound is attained, we consider
the small-black-hole limit.
Recall that the charge parameters $q_I$ have dimensions of
length and that we have set $l=1$.
Upon restoring $l$, this limit corresponds to
$q_I/l\to0$.
Equivalently, one may consider the flat-space limit
$l\to\infty$ at fixed dimensionful charge parameters,
in which the gauging becomes negligible and the theory
reduces to ungauged supergravity
~\cite{Behrndt_1999,Cvetic:1996xz,Horowitz_1996}.

To approach this limit through regular extremal black holes,
all three charge parameters must remain nonzero:
if any of the $q_I$ is set to zero, \eqref{eq:extremalr}
gives $r_{\rm ext}=0$, with vanishing horizon area,
$\CS\propto\big(\prod_I(r_{\rm ext}^2+q_I^2)\big)^{1/2}=0$.
We therefore set $q_I=\e\,c_I$ in units of $l=1$,
where $\e\ll1$ and $c_I$ are fixed positive constants.
In this limit, the extremal horizon radius and the
corresponding mass parameter behave as
\begin{equation} \label{eq:rmuexpand}
    r_{\rm ext}
    = (c_1c_2c_3)^{1/2}\e^{3/2}
    + \CO(\e^{7/2})\,,
    \qquad
    \mu_{\rm ext}
    = 2(c_1c_2c_3)\e^{3}
    + \CO(\e^4)\,.
\end{equation}
Substituting \eqref{eq:rmuexpand} into \eqref{eq:MQS},
we obtain
\begin{equation} \label{eq:2derextbound}
    \Mx-\sum_I Q_I=\CO(\e^4)\,.
\end{equation}
Since $\Mx$ and $Q_I$ are of order $\e^2$,
the inequality \eqref{eq:STUmassinequality} is saturated
at leading order in the small-black-hole limit:
\begin{equation}
    \lim_{\e\to0}\sum_I\frac{Q_I}{\Mx}=1\,.
\end{equation}
Together with \eqref{eq:STUmassinequality}, this establishes
that the outermost extremality bound is attained in the
small-black-hole limit.
In the positive charge sector, it coincides with the BPS
bound of the three-charge black hole in asymptotically
flat spacetime~\cite{Tseytlin_1996,Strominger_1996}.

We now extend the extremality bound to arbitrary signs
of the electric charges.
Reversing the sign of $q_I$ also reverses the sign of $Q_I$ and $\Phi^I$, while the metric and the scalars remain unchanged.
This property follows from the structure of the
two-derivative equations of motion.
For static, purely electric configurations, one has
$F^I\wedge F^J=0$, so that the Chern--Simons term in
\eqref{eq:STUbulk2d} does not contribute to the equations
of motion.
Moreover, since the gauge kinetic matrix is diagonal,
the equations of motion in this sector are invariant under
independent sign flips $A^I\to-A^I$.
The extremal mass is therefore invariant under
$Q_I\to-Q_I$ for each $I$ independently.

Extending the small-black-hole extremality bound to the
entire charge space using this symmetry, we obtain
\begin{equation} \label{eq:2derextboundabs}
    \Mx=|Q_1|+|Q_2|+|Q_3|\,.
\end{equation}
Unlike in Einstein--Maxwell theory with $N$ Abelian gauge
fields, where the extremality bound is invariant under
$SO(N)$ rotations in the canonically normalized charge
space, the scalar-dependent gauge kinetic terms of the
STU model break this continuous rotational symmetry.
Their particular form gives rise to an additive, rather
than quadratic, extremal mass relation.
Accordingly, the outermost extremality bound
\eqref{eq:2derextboundabs} takes the form of an octahedron
rather than a sphere in the charge-to-mass ratio space.
Such non-spherical, and in particular polyhedral,
extremality bounds arising from nontrivial couplings
between gauge and scalar fields have previously been
studied in the context of the WGC in asymptotically flat
spacetimes~\cite{Heidenreich:2015nta,Gendler:2020dfp}.

\begin{figure}[h!]
    \centering
    \includegraphics[width=0.8\linewidth]{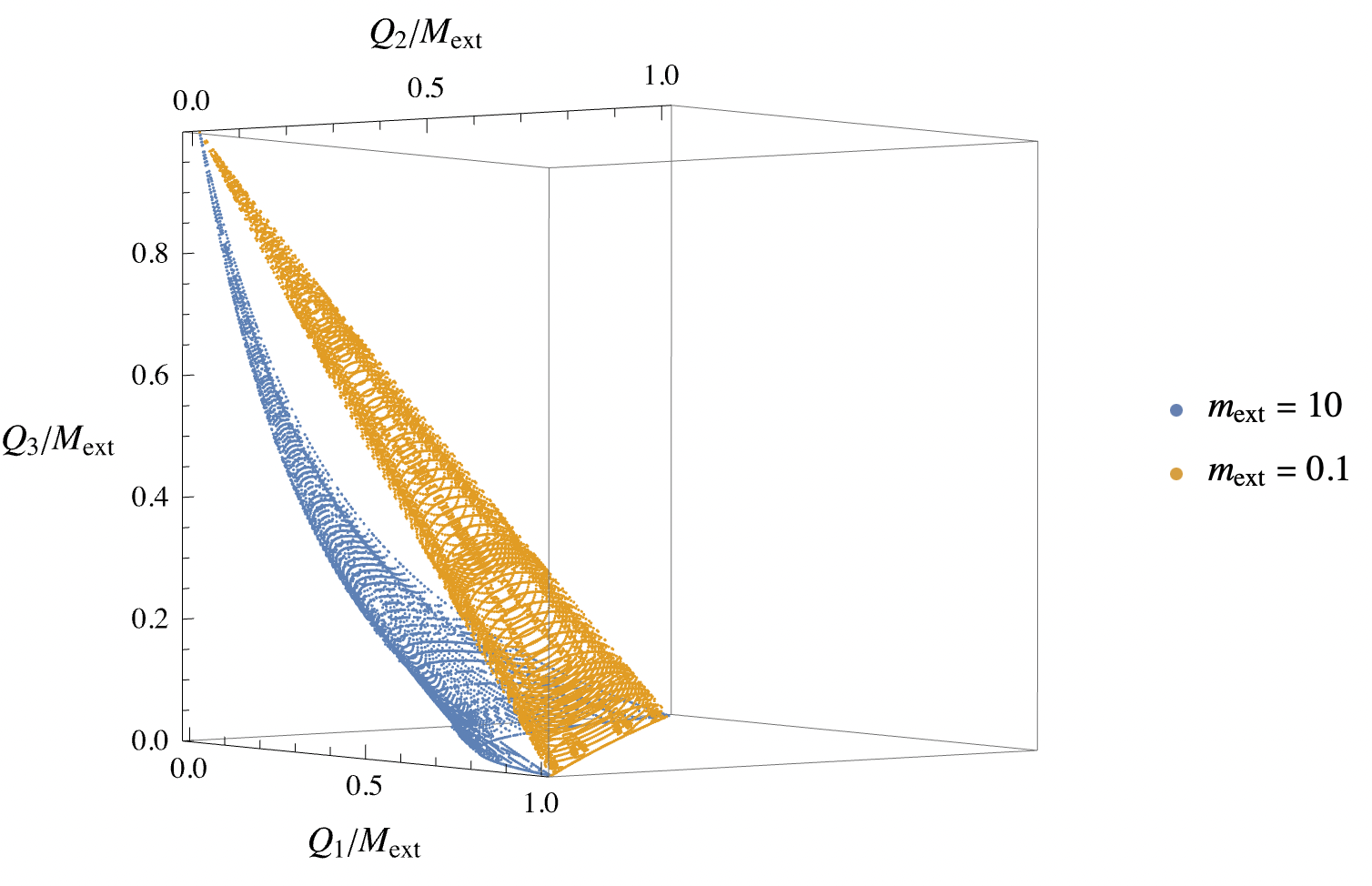}
    \caption{Extremality surfaces in the charge-to-mass ratio
    space $Q_I/M_{\rm ext}$ for different values of $m_{\rm ext}$,
    where $M_{\rm ext}=\frac{\pi}{4G_N}m_{\rm ext}$.}
    \label{fig:2derextboundplot}
\end{figure}

At finite mass, the extremality surfaces lie inside this
octahedron and move inward as the mass increases, as
anticipated in Sec.~\ref{sssec:AdSconvexhull}.
They remain pinned at the vertices corresponding to
singular single-charge configurations.
The extremality surfaces at different masses are illustrated
in Fig.~\ref{fig:2derextboundplot}.

The same octahedral bound governs particle emission along
the charge direction of an extremal black hole.
Using \eqref{eq:extremalr} and \eqref{eq:extremalmu},
the electrostatic potentials at extremality can be expressed as
\begin{equation} \label{eq:STUextremalpotential}
    |\Phi^I_{\rm ext}|
    = \sqrt{1+q_J^2+q_K^2+2r_{\rm ext}^2}\geq1\,,
    \qquad I\neq J\neq K\neq I\,.
\end{equation}
For an emitted state whose charge vector is aligned with
that of the black hole, we therefore have
\begin{equation}
    \frac{\pd\Mx}{\pd Q_I}z_I
    = \sum_I|\Phi^I_{\rm ext}||z_I|
    \geq \sum_I|z_I|\,.
\end{equation}
Since $|\Phi^I_{\rm ext}|\to1$ in the small-black-hole
limit, the strongest emission condition along each charge
direction is $\sum_I|z_I|\geq1$.
Thus, the convex hull condition with respect to
\eqref{eq:2derextboundabs} is equivalent to requiring
radial particle emission to be kinematically allowed
for every regular extremal black hole.

In the dual SCFT, the $\BC^3/\BZ_\n$ quiver gauge theory,
consider the gauge-invariant chiral operators%
\footnote{Here $\Phi_I$ denote the $\n N\times\n N$ matrices
of the parent $\CN=4$ theory restricted to their
$\BZ_\n$-invariant components, \ie block matrices whose
non-vanishing $N\times N$ blocks are the bifundamentals
listed in Table~\ref{table:mattercontents}.
The traces $\Tr\,\Phi_I^k$ correspond to sums of traces along
closed paths of the quiver and can be nonzero only when
$k\equiv0\pmod\n$ for $I=1,2$, or $2k\equiv0\pmod\n$
for $I=3$.}
\begin{equation} \label{eq:chiraloperator}
    \Tr\,\Phi_I^{\n} \quad (I=1,2,3)\,.
\end{equation}
These operators are chiral primaries, whose scaling dimensions
and charges are given by
\begin{equation}
    \Delta=\tfrac32 R = Q_1+Q_2+Q_3\,, \quad
    \left(Q_J\textrm{ of } \Tr\,\Phi_I^{\n}\right)
    = \n\,\d_{IJ}\,.
\end{equation}
Their charge-to-dimension ratios are therefore
$Q_J/\D=\d_{IJ}$, and the convex hull of these vectors
and those of their conjugates precisely reproduces the
octahedron defined by \eqref{eq:2derextboundabs}.
These ratios are protected by supersymmetry and hence
receive no quantum corrections.
The convex hull condition is thus satisfied for extremal
black holes of any mass at the two-derivative level.

We now compare the octahedral extremality bound with \eqref{eq:modWGC} proposed in \cite{Cho:2023koe}.
For theories with multiple $U(1)$ flavor symmetries, the
conjecture requires the convex hull of appropriately
normalized charge-to-dimension vectors to contain the
unit ball in the flavor charge space.
While the unit ball was motivated by the spherical
extremality bound of RN black holes, the gravitational
extremality bound in this model is octahedral.
We will compare the two geometries in the full charge
space, including the R-charge direction.

To this end, we change the charge basis from $Q_I$ to
the superconformal R-charge and flavor charges of the
dual SCFT. Using the field theory data summarized in
App.~\ref{app:anomalycoefficients}, we choose two
non-R $U(1)$ flavor symmetries that are mutually orthogonal
with respect to the inner product defined in
\cite{Cho:2023koe}:
\begin{equation} \label{eq:QtoRandF}
    R = \frac{2}{3}(Q_1+Q_2+Q_3)\,, \quad
    F_1 = Q_1 - Q_2\,, \quad
    F_2 = Q_1 + Q_2 - 2Q_3\,.
\end{equation}
In terms of $R$, $F_1$, and $F_2$, the outermost
extremality bound \eqref{eq:2derextboundabs} reads
\begin{equation} \label{eq:2derextboundRF}
    M_{\rm ext} = \begin{cases}
    \displaystyle \frac32 R
        & (Q_1>0,\;Q_2>0,\;Q_3>0),\\[1.25ex]
    \displaystyle \frac12 R + \frac23 F_2
        & (Q_1>0,\;Q_2>0,\;Q_3<0),\\[1.25ex]
    \displaystyle \frac12 R + F_1 - \frac13 F_2
        & (Q_1>0,\;Q_2<0,\;Q_3>0),\\[1.25ex]
    \displaystyle -\frac12 R + F_1 + \frac13 F_2
        & (Q_1>0,\;Q_2<0,\;Q_3<0).
    \end{cases}
\end{equation}
The remaining four faces follow from the symmetry
$\Mx(-Q_I)=\Mx(Q_I)$, \ie by reversing the signs of all
$Q_I$ in the conditions and the overall sign of the
corresponding right-hand sides.
We normalize the flavor charges according to the modified
holographic WGC and the R-charge according to the BPS bound:
\begin{equation} \label{eq:RFnormalization}
    \tilde{R}=\frac32R\,, \quad
    \tilde{F}_i = \sqrt{\frac{12(3\ttc-2\tta)}{k_{F_i}}}F_i\,.
\end{equation}
The normalization factors are given in
\eqref{eq:(3c-2a)/kF}.

\begin{figure}[h!]
    \centering
    \includegraphics[width=0.5\linewidth]{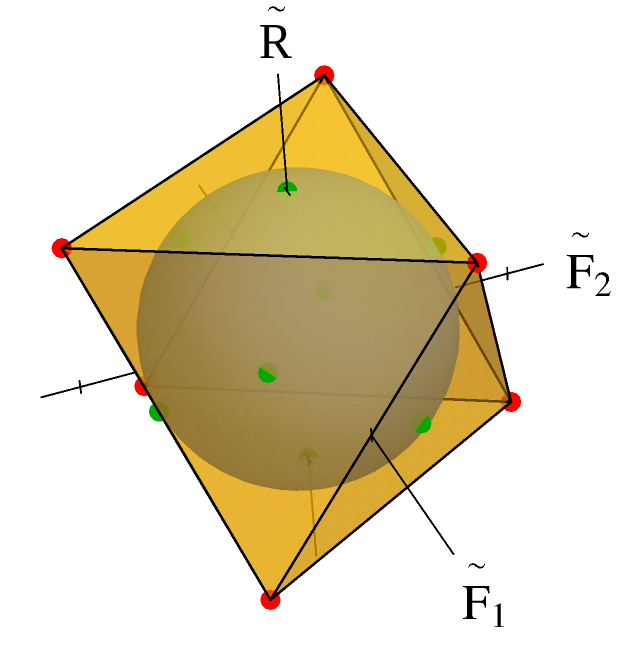}
    \caption{The outermost extremality bound at the two-derivative level in the normalization \eqref{eq:RFnormalization}, which coincides with the boundary of the convex hull generated by the chiral primaries $\Tr\,\Phi_I^{\n}$ and their conjugates (red dots). The green dots mark the points of tangency with the unit sphere.}
    \label{fig:modWGC}
\end{figure}

Remarkably, in this normalization, the outermost extremality
bound at the two-derivative level takes the form of a regular
octahedron circumscribing the unit sphere, with the points
of tangency at the centers of all eight faces, as shown in
Fig.~\ref{fig:modWGC}.
The two faces at $\tilde{R}/\Mx=\pm1$ correspond to the BPS
and anti-BPS bounds, while the remaining six faces correspond
to the mixed-sign charge sectors.
The chiral primaries and their conjugates lie at the six
vertices of the octahedron.
At this order, however, the two conjectures in \cite{Nakayama:2015hga,Cho:2023koe}
give the same normalization, since $\tta=\ttc$ at leading
order in $N$.

On the CFT side, the ratios $(3\ttc-2\tta)/k_{F_i}$ in
\eqref{eq:(3c-2a)/kF} are independent of $N$.
Consequently, the exact tangency between the convex hull
generated by the protected operators and the unit sphere
persists at finite $N$.
In contrast, using $\ttc$ instead
of $3\ttc-2\tta$ rescales the flavor axes by a factor of
$\sqrt{\ttc/(3\ttc-2\tta)}<1$, so that the unit sphere
protrudes through the six non-horizontal faces.
Note that both conjectures in \cite{Nakayama:2015hga,Cho:2023koe} are satisfied in the flavor
charge plane, where the projected convex hulls are
regular hexagons with
inradii $\sqrt{\frac32(1-\frac{1}{2N^2})}$ and
$\sqrt{\frac32}$, respectively.
The exact tangency shown in Fig.~\ref{fig:modWGC}
is thus a property of the convex hull in the full charge
space including the R-charge direction, rather than
a saturation of the modified holographic WGC itself.

\subsection{Higher-derivative corrections} \label{ssec:hdcorrection}

We now compute the leading higher-derivative correction to the extremality bound of Sec.~\ref{ssec:CHCandholoWGC} using the supersymmetric effective action of \cite{Cassani:2024tvk}.

For four-dimensional SCFTs with weakly coupled Einstein gravity duals in AdS$_5$, the central charges $\tta$ and $\ttc$ coincide at leading order in the large-$N$ expansion~\cite{Henningson_1998,Blau_1999}.
It is then natural to take into account the four-derivative terms in the bulk that reproduce the $\CO(N^0)$ contribution to $\ttc-\tta$.
For the $\BC^3/\BZ_\n$ orbifold model, matching the Chern--Simons couplings to the 't~Hooft anomalies of the dual SCFT gives 
\begin{equation} \label{eq:G_Nandalpha}
    G_N = \frac{\pi l^3}{2\n N^2}\,, \quad 
    \a = \frac{l^2}{4N^2} = \frac{\n G_N}{2\pi l}\,.
\end{equation}

To apply the Reall--Santos method reviewed in Sec.~\ref{ssec:hdreview}, we first need to verify that the uncorrected solution suffices to evaluate the on-shell action to first order in $\a$.
For asymptotically AdS black holes, fixing the thermodynamic potentials is more subtle than in flat space, since the higher-derivative terms can also modify the AdS vacuum and the asymptotics of the solution, and they come with corresponding boundary terms and holographic counterterms.
Cassani, Ruipérez and Turetta addressed these subtleties first in $5d$ $\CN=2$ minimal gauged supergravity~\cite{Cassani:2022lrk} and then in the presence of vector multiplets with scalar fields~\cite{Cassani:2024tvk}.
For the black hole solution \eqref{eq:2dersol}, the scalar fields have only normalizable modes, as can be seen from the absence of $r^{-2} \log r$ terms in the large-$r$ expansion of $X^I$.
In this case, their analysis shows that the Reall--Santos method remains valid provided the corrected solution obeys the same Dirichlet boundary conditions and the four-derivative terms do not shift the AdS vacuum values of the scalar fields.

Each term in the on-shell action \eqref{eq:totalonshellaction} receives an $\CO(\a)$ correction~\cite{Cassani:2022lrk,Cassani:2024tvk}.
The bulk correction is constructed directly in five dimensions from the supersymmetric invariants of $\CN=2$ gauged supergravity.
The Gauss--Bonnet term requires a boundary term so that the variational problem remains well posed with Dirichlet boundary conditions to fix the thermodynamic potentials.
The counterterms required for holographic renormalization retain their two-derivative form, with coefficients corrected at order $\a$ so that the total on-shell action remains finite~\cite{Cassani_2023}.
Finally, we subtract the corrected AdS$_5$ vacuum action.
We omit the lengthy expression for the $\CO(\a)$ correction
to the on-shell action in terms of the uncorrected black
hole parameters $(r_h,q_I)$.

Unlike the two-derivative case, even on the static and purely electric solution, the four-derivative correction to the on-shell action contains terms proportional to $q_I q_J$ with $I\neq J$ and thus depends on the relative signs of the charges.
Thus we must retain the sign of each parameter $q_I$ throughout the calculation.
Since the correction is invariant under permutations of the charges and a simultaneous reversal of all three signs, it suffices to consider the $(+,+,+)$ and $(-,+,+)$ octants, which we denote by the subscripts $+$ and $-$, respectively.

To investigate how the octahedral extremality bound \eqref{eq:2derextboundabs} is modified by the four-derivative terms, we focus on the small-black-hole regime and parametrize $q_I$ as
\begin{equation} \label{eq:parameterexpansion}
    q_I = \e \s_I c_I\,, \quad \e \ll 1\,, \quad \s_I = \pm 1\,, \quad c_I \sim \CO(1)\,.
\end{equation}
In what follows, we first expand in $\a$ at fixed physical charges and subsequently expand each coefficient in $\e$. We also use $\sum_{\rm cyc}$ to denote the sum over $(I,J,K)=(1,2,3),(2,3,1),(3,1,2)$.

\paragraph{Extremal mass}
By \eqref{eq:MextfromG}, the correction to the extremal mass at fixed physical charges can be obtained directly from the four-derivative part of the on-shell action.
In the normalization $M_{{\rm ext},\pm} = \frac{\pi}{4G_N}m_{{\rm ext},\pm}$, we find
\begin{subequations} \label{eq:mextpm}
    \begin{align}
    m_{{\rm ext},+} ={}& \e^2\sum_I c_I^2 + 3\e^3c_1c_2c_3
    + \a\Biggl[ -\frac{\e^2}{6}\sum_{\rm cyc} \frac{c_I^2(c_J^2-c_K^2)^2}{c_J^2c_K^2} \notag\\
    &\qquad + \frac{\e^3c_1c_2c_3}{3}\sum_{\rm cyc} \frac{(c_I^2-c_J^2)(c_I^2-c_K^2)}{c_I^4}
    \Biggr] + \CO(\e^4,\a\e^4,\a^2)\,, \label{eq:mextplus} \\[1ex]
    m_{{\rm ext},-} ={}& \e^2\sum_I c_I^2 + 3\e^3c_1c_2c_3
    + \a\Biggl\{ -\frac49 - \frac{\e^2}{9}\sum_{\rm cyc}
    \biggl[ (10+9\delta_{I1})c_I^2 + (1+4\delta_{I1})\frac{c_J^2c_K^2}{c_I^2} \biggr] \notag\\
    &\qquad + \frac{\e^3c_1c_2c_3}{9} \biggl[ -46 + \sum_{\rm cyc}(1+4\delta_{I1})
    \frac{(c_I^2-c_J^2)(c_I^2-c_K^2)}{c_I^4} \biggr]\Biggr\} + \CO(\e^4,\a\e^4,\a^2)\,.
    \label{eq:mextminus}
    \end{align}
\end{subequations}
An important difference between the two octants is the presence of the charge-independent term $-\frac49\a$ in \eqref{eq:mextminus}.
Consequently, the relative correction to the extremal mass is generically of order $\a$ in the $(+,+,+)$ octant and of order $\a/\e^2$ in the $(-,+,+)$ octant.
Throughout the following discussion, we assume that the higher-derivative expansion remains perturbatively controlled. In particular, we require the correction to the extremal mass to be much smaller than its two-derivative value.

\paragraph{Extremality bound}
We now examine how these corrections modify the extremality bound in the charge-to-mass ratio space.
Recall that, at the two-derivative level, the extremal mass saturates \eqref{eq:2derextboundabs} at leading order in the small-black-hole limit. To compare the corrected extremality bound with the convex hull generated by the protected operators of Sec.~\ref{ssec:CHCandholoWGC}, we define
\begin{equation} \label{eq:Zexpression}
    Z_\pm \equiv \frac{\sum_I |Q_I|}{\Mx} = Z^{(0)} + \a Z^{(1)}_\pm + \CO(\a^2)\,.
\end{equation}
Keeping the leading terms in the $\e$ expansions of $Z^{(0)}-1$ and $Z^{(1)}_\pm$ separately, we find
\begin{subequations} \label{eq:Zpm}
    \begin{align}
    & Z_+ = 1 - \e^2 \frac{\sum_{\rm cyc}c_J^2c_K^2}{2\sum_I c_I^2}
    + \a\left( \frac{1}{6\sum_I c_I^2}\sum_{\rm cyc} 
      \frac{c_I^2(c_J^2-c_K^2)^2}{c_J^2c_K^2}\right) + \cdots\,, \label{eq:Zplus} \\
    & Z_- = 1 - \e^2 \frac{\sum_{\rm cyc}c_J^2c_K^2}{2\sum_I c_I^2}
    + \frac{\a}{\e^2} \left( \frac{4}{9\sum_I c_I^2} \right) + \cdots\,. \label{eq:Zminus}
    \end{align}
\end{subequations}
The term of order $\a/\e^2$ in \eqref{eq:Zminus} originates from the charge-independent contribution to the extremal mass in \eqref{eq:mextminus}.

\paragraph{Electrostatic potentials}
The local particle emission condition is governed by the electrostatic potentials of the extremal black hole. By the first law at zero temperature,
\begin{equation} \label{eq:Phiexpression}
    \Phi^I_{\pm} = \left( \frac{\pd M_{\rm ext,\pm}}{\pd Q_I} \right)_{Q_J,Q_K}
    = \Phi^{I}_{(0)} + \a \Phi^I_{(1),\pm} + \CO(\a^2)\,,
\end{equation}
where $(I,J,K)$ is any cyclic permutation of $(1,2,3)$, with no sum over these indices.
We find
\begin{subequations} \label{eq:Phipm}
    \begin{align}
    & \s_I \Phi^I_+ = 1+\frac{\e^2}{2}(c_J^2+c_K^2)
    + \frac{\a}{3} \left(1+\frac{c_J^2c_K^2}{c_I^4} -\frac{c_K^2}{c_J^2} 
    - \frac{c_J^2}{c_K^2}\right)+\cdots\,, \label{eq:Phiplus} \\
    & \s_I\Phi^I_- = 1+\frac{\e^2}{2}(c_J^2+c_K^2)  + \frac{\a}{9}\Biggl(-10-9\d_{I,1} \notag\\ 
    &\qquad \qquad \qquad + (1+4\d_{I,1})\frac{c_J^2c_K^2}{c_I^4} 
    - (1+4\d_{J,1})\frac{c_K^2}{c_J^2} - (1+4\d_{K,1})\frac{c_J^2}{c_K^2}\Biggr)+\cdots\,. \label{eq:Phiminus}
    \end{align}
\end{subequations}
The charge-independent term $-\frac49\a$ in \eqref{eq:mextminus} drops out after differentiation.
Consequently, the four-derivative corrections to the electrostatic potentials are generically of order $\a$ in both octants.

The expansions of $Z_\pm$ and $\Phi^I_\pm$ through order $\e^2$ at each order in $\a$ retained here are given in App.~\ref{app:expansioncoefficients}.

\paragraph{Convex hull and local particle emission condition}
We now examine whether the protected operators of Sec.~\ref{ssec:CHCandholoWGC} and their conjugates continue to satisfy the convex hull condition and the local particle emission condition in the presence of higher-derivative corrections.
We work in the small-charge regime $\a^{1/2}\ll\e\ll1$,
so that the mass shift in \eqref{eq:mextpm} is perturbative
in both octants. We assume separately that the black hole
lies within the semiclassical regime of the effective theory.

The charge-to-mass ratio vector of an extremal black hole lies in the convex hull generated by the charge-to-dimension vectors of the chiral operators \eqref{eq:chiraloperator} and their conjugates when
\begin{equation}
    Z_\pm \le 1\,.
\end{equation}

In the $(+,+,+)$ octant, the leading correction in \eqref{eq:Zplus} is positive for fixed $c_I$ that are not all equal. The extremality bound then shifts outward by an amount of order $\a$, which is smaller than the two-derivative gap $1-Z^{(0)}$ of order $\e^2$.
Thus the extremality bound remains inside the octahedron.

In the $(-,+,+)$ octant, the leading correction to $Z_-$ in \eqref{eq:Zminus} is positive and of order $\a/\e^2$. As we decrease the black hole size at fixed $\a>0$, this outward shift grows while the inward shift due to AdS curvature decreases as $\e^2$, and the two terms compete at $\e \sim \a^{1/4}$. The first order result thus predicts that the extremality bound crosses the octahedral face $Z_-=1$ at this scale.

At fixed potentials, the relative correction to the extremal Gibbs free energy scales as
\begin{equation}
    \frac{|\Delta G_{\rm ext}|}{|G_{\rm ext}^{(0)}|} \sim\frac{\a}{\e^4}\,.
\end{equation}
Requiring the four-derivative correction to remain subleading in the on-shell action as well would therefore impose the stronger lower bound $\e \gg \a^{1/4}$.
The derivative expansion in $\a$, however, need not
break down at the crossing.
Since the radius $R_3$ of the $S^3$ horizon scales
as $\e$ in AdS units, the four-derivative terms are
locally suppressed relative to the two-derivative terms
by a factor of $\a/R_3^2\sim\e^2\sim\sqrt{\a}\ll1$.
Whether the full string theory description remains
under perturbative control at this scale requires
a separate analysis.

The local particle emission condition~\eqref{eq:localconvexhull} can be tested in both octants at once.  For fixed $c_I$, the four-derivative correction to each electrostatic potential is of order $\a$ or smaller. Hence \eqref{eq:Phipm} gives, to first order in $\a$,
\begin{equation}
    \s_I\Phi^I_\pm-1
    =\frac{\e^2}{2}(c_J^2+c_K^2)+\CO(\e^3,\a)>0
    \qquad\text{for each } I\,,
\end{equation}
with no sum over $I$.
Thus, for each $I$, emission of the particle dual to $\Tr\,\Phi_I^\n$ is kinematically allowed if $Q_I>0$, and emission of its antiparticle is allowed if $Q_I<0$.

Since the local particle emission condition is linear in $z_I$, it is also satisfied by any convex combination of these three charge-to-mass ratio vectors, including the one parallel to the black hole charge vector.
Thus, the protected operators suffice to satisfy the local particle emission condition in both octants, even when $Z_->1$.

A further caveat concerns the edges of the octahedron,
where one charge becomes small compared with the other two
and the small-charge expansion breaks down.
For instance, as $c_1\to0$ at fixed $c_2,c_3>0$, the coefficients $\z_{\pm,0}$ and $\varphi^1_{\pm,0}$ in App.~\ref{app:expansioncoefficients} diverge as $c_1^{-2}$ and $c_1^{-4}$, respectively. 
The hierarchy $\a\ll\e^2$ alone then ceases to justify the preceding comparisons.
As discussed in Sec.~\ref{ssec:CHCandholoWGC}, setting $q_1=0$ gives $r_{\rm ext}=0$ and a singular two-derivative solution with vanishing horizon area. The two-charge bound therefore cannot be obtained by simply setting $c_1=0$ in the perturbative three-charge result.

A similar issue arises for small black holes in string theory.
In certain compactifications, higher-derivative corrections can generate a finite horizon area and an entropy in agreement with microscopic state counting~\cite{Sen:1995in,Dabholkar:2004yr}.
Whether the singularity is resolved in the present model requires a separate analysis. If the corrected two-charge solution admits a regular $\mathrm{AdS}_2\times S^3$ near-horizon geometry, its horizon data could be studied using the entropy function formalism~\cite{Sen:2005wa,Sen:2007qy} and its five-dimensional applications~\cite{Sen:2005kj,Castro:2007hc}.
We leave the determination of the corrected extremality bound and the allowed emission channels near the edges of the octahedron to future work.

\section{Weak Gravity Conjecture in AdS$_5$/CFT$_4$}\label{sec:wgcinads}

In this section, we study the implications of the Weak Gravity Conjecture (WGC) in the context of the AdS$_5$/CFT$_4$ correspondence. 
We shall not focus on a specific string/M-theory embedding, but rather on the general features of the AdS$_5$/CFT$_4$ correspondence that are relevant to the WGC.
Throughout this section, we refer to a CFT$_4$ as holographic
if it admits a large $N$ limit with a weakly coupled
Einstein gravity dual in AdS$_5$ containing a single
massless graviton.

We first analyze the convex hull condition in consistently truncated 5d gauged supergravity.
We then translate these results into large $N$ constraints on 4d holographic SCFTs.
Finally, we explore a possible extension of these constraints
to finite $N$.

\subsection{Convex hull condition in AdS$_5$}

We analyze the convex hull condition in 5d $\mathcal N=2$ gauged
supergravity coupled to vector multiplets. We consider string/M-theory
compactifications with a supersymmetric AdS$_5$ vacuum that admit a
consistent truncation to the gravity multiplet and $n_{\mathrm V}$
massless Abelian vector multiplets. We require that the $n_{\mathrm V}+1$
gauge fields retained in the truncation, including the graviphoton,
span the full Cartan subalgebra of the unbroken gauge group in the
AdS$_5$ vacuum. This is a nontrivial requirement, since a consistent
truncation may omit some of the massless gauge fields of the compactification.

In Sec.~\ref{sec:modZnu}, we analyzed the convex hull
condition using the explicit three-charge black hole
solution of the STU model.
Here we ask how much of that analysis can be carried out
without knowing the full asymptotically AdS$_5$ solution.
We use the attractor mechanism and the radial flow in the
corresponding ungauged theory to determine the extremal
mass for arbitrary electric charges, including configurations
with charges of both signs.
We then relate this result to the outermost extremality
bound in AdS$_5$ through the small black hole limit.

In 5d $\mathcal N=2$ supergravity, the $n_{\mathrm V}$ real scalars
in the vector multiplets parametrize a very special real manifold
$\mathcal M_{\mathrm V}$. It is a connected component of a cubic
hypersurface in an $(n_{\mathrm V}+1)$-dimensional ambient
space~\cite{Josse:2021put},
\begin{equation}
    \mathcal V(h)\equiv C_{IJK}h^Ih^Jh^K=1\,,
    \qquad I,J,K=1,\ldots,n_{\mathrm V}+1\,,
\end{equation}
where $C_{IJK}$ is a constant, completely symmetric tensor that determines the vector multiplet couplings.

We restrict our discussion to the consistent truncations classified
in \cite{Josse:2021put}. Within this classification,
$\mathcal M_{\mathrm V}$ is necessarily a symmetric space.
The allowed vector multiplet geometries belong to the generic Jordan
family or to one of the three magical supergravity theories associated
with the real, complex, and quaternionic division
algebras~\cite{Josse:2021put}.
These theories admit a common description in terms of Euclidean
Jordan algebras~\cite{Gunaydin:1983bi,Gunaydin:1984ak}.
For $n_{\mathrm V}\geq 2$, a linear transformation of the ambient
coordinates brings the cubic polynomial to the form
\begin{equation}
\mathcal V(h)=\det_J h\,,
\end{equation}
where $J$ is a Euclidean Jordan algebra of rank three and $\det_J$
is its cubic norm. The following argument is written for rank three.%
\footnote{For $n_{\mathrm V}=1$ and $0$, the cubics $xy^2$ and
$x^3$ are obtained by identifying two or all three STU entries,
respectively. We use the trace and determinant inherited from STU.
For example, the covector $Q_x x+Q_y y$ on $(x,y,y)$ is represented
by $(Q_x,Q_y/2,Q_y/2)$. The flow below preserves these identifications.
Whenever an individual frame element is used to attain a repeated
eigenvalue, one takes the average of the idempotents for the
identified entries.}
The STU model of Sec.~\ref{sec:modZnu} belongs to the generic Jordan
family with two vector multiplets. In this case,
\begin{equation}
J=\mathbb R\oplus\mathbb R\oplus\mathbb R\,,
\qquad
\det_J h=h^1h^2h^3\,.
\end{equation}

Let $e$ and $\circ$ denote the identity element and the product of $J$,
respectively. By the spectral theorem for Euclidean Jordan algebras,
any element $X\in J$ admits a spectral
decomposition~\cite{Ferrara:2006xx}
\begin{equation}
X=\sum_{i=1}^{3}\lambda_i(X)E_i\,,
\end{equation}
where $\lambda_i(X)$ are real eigenvalues and $E_i$ form a Jordan frame satisfying
\begin{equation}
E_i\circ E_j=\delta_{ij}E_i\,,
\qquad
\sum_{i=1}^{3}E_i=e\,,
\qquad
\operatorname{Tr}_J E_i=1\,.
\end{equation}
In terms of the eigenvalues, the Jordan trace and determinant are given by
\begin{equation}
\operatorname{Tr}_J X=\sum_{i=1}^{3}\lambda_i(X)\,,
\qquad
\det_J X=\prod_{i=1}^{3}\lambda_i(X)\,.
\end{equation}
In particular, the eigenvalues are the three real roots, counted with
multiplicity, of the characteristic equation
\begin{equation}
    \mathcal V(\lambda e-X)=0\,.
    \label{eq:jc-roots}
\end{equation}
The number of independent electric charges is $\dim J=n_{\mathrm V}+1$.
The Jordan frame generally depends on the element being diagonalized.

We also define the trace inner product
\begin{equation}
\langle X,Y\rangle
\equiv\operatorname{Tr}_J(X\circ Y)
\end{equation}
and the positive cone
\begin{equation}
J_+\equiv
\left\{X\in J \, \big| \,
\lambda_i(X)\geq0
\quad\text{for all }i\right\}\,.
\end{equation}
We choose the physical branch of the cubic hypersurface to be the connected component containing the identity element $e$. The scalar manifold is then given by
\begin{equation}
\mathcal M_{\mathrm V}
=\left\{h\in J_+
\, \big| \, \det_J h=1\right\}\,.
\end{equation}
An important property of Euclidean Jordan algebras is that $J_+$ is self-dual with respect to the trace inner product,
\begin{equation}
    J_+=J_+^*\equiv\left\{
Y\in J \, \big| \,
\langle X,Y\rangle\geq0
\quad\text{for all }X\in J_+
\right\}\,.
\end{equation}
In particular, any two elements of $J_+$ have nonnegative trace
inner product, even when they are diagonal in different frames.

We now consider static, spherically symmetric, electrically
charged black holes in asymptotically AdS$_5$ spacetime.
As discussed in Sec.~\ref{sssec:AdSconvexhull}, along a ray
in charge space parametrized by $Q_I=Q n_I$, with $Q>0$
and fixed $n_I$, the first law of black hole thermodynamics
and the Smarr relation imply~\cite{Kastor:2009wy,Cvetic:2010jb}
\begin{equation}
    \frac{d}{dQ}
    \left(\frac{M_{\mathrm{ext}}}{Q}\right)>0\,.
    \label{eq:jc-smarr}
\end{equation}
Assuming that the relevant extremal branches extend to
the small black hole limit, the outermost extremality
bound is therefore reached in this limit.
We further assume that the flat-space extremality bound
is recovered as the effects of the AdS curvature become
negligible.
It then suffices to analyze the corresponding ungauged
theory with the asymptotic values of the scalar fields
fixed at their AdS vacuum values.

Since the group of linear transformations preserving the cubic
norm and the positive cone acts transitively on
$\mathcal M_{\mathrm V}$~\cite{Ferrara:2006xx}, we can choose
a basis in which $h_\infty=e$, where $h_\infty$ denotes the
asymptotic value of $h$.
The electric charges transform in the dual representation,
leaving the pairing $Q_I X^I$ invariant.
Using the trace inner product, we identify the charge covector
$Q_I$ with an element $\mathcal Q\in J$ through
\begin{equation}
    Q_I X^I=\langle\mathcal Q,X\rangle
    \qquad \text{for all } X\in J\,.
\end{equation}
In 5d $\mathcal N=2$ ungauged supergravity, the electric
central charge is given by a scalar-dependent linear
combination of the electric charges~\cite{Meessen:2011bd},
\begin{equation}
    \mathcal Z(h,\mathcal Q)
    =Q_I h^I
    =\langle\mathcal Q,h\rangle\,,
\end{equation}
where we adopt the same charge normalization as in the STU
model considered in Sec.~\ref{sec:modZnu}.
The supersymmetry algebra then implies the BPS bound
\begin{equation}
    M\geq |\mathcal Z(h_\infty,\mathcal Q)|
    =|\langle\mathcal Q,e\rangle|
    =|\operatorname{Tr}_J\mathcal Q|
    =\left|\sum_{i=1}^3\lambda_i(\mathcal Q)\right|\,.
\end{equation}
For the STU model, the three Jordan eigenvalues of
$\mathcal Q$ are simply the three electric charges $Q_I$.
As we have seen in \eqref{eq:2derextboundabs}, the BPS
bound is strictly weaker than the extremality bound whenever
the electric charges have different signs.
This observation naturally raises the question of whether
the extremal mass for a general Jordan algebra is given by
the sum of the absolute values of the Jordan eigenvalues.
To answer this question, we must also consider non-BPS
extremal black holes.

For this purpose, let us first introduce the black hole
potential governing the radial evolution of the scalar fields.
In our conventions, the gauge kinetic matrix and the scalar
metric are given by~\cite{Meessen:2011bd}
\begin{equation}
    A_{IJ}(h)
    =-\left.\partial_I\partial_J\log\mathcal V(h)
      \right|_{\mathcal V=1}\,,
    \qquad
    G_{xy}=A_{IJ}\,\partial_x h^I\,\partial_y h^J\,,
\end{equation}
where $\partial_I$ and $\partial_x$ denote differentiation with respect to
the ambient coordinates $h^I$ and the local coordinates $\phi^x$ on $\mathcal M_{\mathrm V}$, respectively.
For purely electric configurations, the Chern--Simons term
does not contribute to the equations of motion, since
$F^I\wedge F^J=0$.
The Maxwell equations therefore reduce to
\begin{equation}
    d\left(A_{IJ}(h)\star F^J\right)=0\,,
\end{equation}
which imply that the fluxes through spheres of constant $t$ and $r$
are independent of $r$. With $F^I=dA^I$, $\varepsilon_{tr\ldots}>0$,
and outward orientation on $S^3_r$, the charge convention of
\eqref{eq:2dersol} and \eqref{eq:MQS} is
\begin{equation}
    Q_I=-\frac{1}{16\pi G_N}
    \int_{S^3_r} A_{IJ}(h)\star F^J\,.
    \label{eq:jc-flux}
\end{equation}
By spherical symmetry, the orthonormal electric components are
\begin{equation}
    E^I(r)\equiv F^I_{\hat t\hat r}
    =\frac{16\pi G_N}{\mathcal A_3(r)}A^{IJ}(h)Q_J\,,
\end{equation}
where $\mathcal A_3(r)$ is the area of $S^3_r$ and
$A^{IJ}$ is the inverse of $A_{IJ}$.
It follows that the electric contribution to the energy
density is proportional to
\begin{equation}
    A_{IJ}(h)E^I E^J
    =\left(\frac{16\pi G_N}{\mathcal A_3(r)}\right)^2
    A^{IJ}(h)Q_IQ_J\,.
\end{equation}
The scalar and charge dependence is thus encoded in the positive
black hole potential~\cite{Meessen:2011bd,Meessen:2011aa}
\begin{equation}
    V_{\mathrm{BH}}(h,\mathcal Q)
    \equiv A^{IJ}(h)Q_IQ_J\,.
    \label{eq:BHpotential}
\end{equation}

To express this potential in terms of Jordan eigenvalues,
we introduce the quadratic representation and its action on the
cubic norm~\cite{Ferrara:2006xx}
\begin{equation}
    \mathcal P(a)X
    \equiv 2a\circ(a\circ X)-(a\circ a)\circ X\,,
    \qquad
    \mathcal V(\mathcal P(a)X)
    =\mathcal V(a)^2\mathcal V(X)\,.
    \label{eq:jc-quadratic}
\end{equation}
For $h\in\mathcal M_{\mathrm V}$, the self-adjoint map
$D_h\equiv\mathcal P(h^{1/2})$ preserves the cubic norm and
satisfies $D_h e=h$.
Here $h^{1/2}$ is obtained by taking the positive square root
of each eigenvalue of $h$.
Let $g$ be any invertible linear transformation preserving the cubic norm
and the positive cone such that $ge=h$.
One possible choice is $g=D_h$.
Since $\mathcal V(gX)=\mathcal V(X)$ for all $X\in J$,
differentiating its logarithm twice and evaluating at $X=e$
yields
\begin{equation}
    A_{IJ}(h)g^I{}_K g^J{}_L=A_{KL}(e)\,.
    \label{eq:gaugekinetictransformation}
\end{equation}
On the other hand, expanding the logarithm of the cubic norm
around the identity element, we obtain
\begin{equation}
    \begin{aligned}
        \log\mathcal V(e+tX)
        &=\sum_{i=1}^3\log(1+t\lambda_i(X))=t\operatorname{Tr}_J X
        -\frac{t^2}{2}\operatorname{Tr}_J(X^2)
        +\mathcal O(t^3)\,.
    \end{aligned}
\end{equation}
It follows that the gauge kinetic matrix at $e$ coincides
with the trace inner product,
\begin{equation}
    A_{IJ}(e)X^I Y^J
    =\operatorname{Tr}_J(X\circ Y)
    =\langle X,Y\rangle\,.
    \label{eq:gaugekineticidentity}
\end{equation}

We now define the dressed charge $\mathcal Q_g\in J$
associated with $g$ by
\begin{equation}
    \mathcal Q_g\equiv g^\dagger\mathcal Q\,,
\end{equation}
where $g^\dagger$ denotes the adjoint of $g$ with respect
to the trace inner product.
By definition, we have
\begin{equation}
    \langle\mathcal Q_g,X\rangle
    =\langle\mathcal Q,gX\rangle
    =Q_I g^I{}_J X^J\,.
\end{equation}
Taking the inverse of \eqref{eq:gaugekinetictransformation}
and using \eqref{eq:gaugekineticidentity}, we can express
the black hole potential in terms of the dressed charge as
\begin{equation}
    \begin{aligned}
        V_{\mathrm{BH}}(h,\mathcal Q)
        &=A^{IJ}(h)Q_IQ_J
        =A^{KL}(e)
        \left(Q_I g^I{}_K\right)
        \left(Q_J g^J{}_L\right)\\
        &=\langle\mathcal Q_g,\mathcal Q_g\rangle
        =\operatorname{Tr}_J(\mathcal Q_g^2)
        =\sum_{i=1}^3\lambda_i(\mathcal Q_g)^2\,.
    \end{aligned}
    \label{eq:jc-potential}
\end{equation}

Although the dressed charge $\mathcal Q_g$ depends on
the choice of $g$, its eigenvalues are uniquely determined
by $h$ and $\mathcal Q$.
To see this, take another such transformation $g'$ with $g'e=h$
and define $k\equiv g^{-1}g'$.
By construction, $k$ preserves the cubic norm and satisfies
$ke=e$.
Consequently,
\begin{equation}
    \mathcal V(\lambda e-kX)
    =\mathcal V\bigl(k(\lambda e-X)\bigr)
    =\mathcal V(\lambda e-X)\,,
\end{equation}
which implies that $k$ preserves the Jordan eigenvalues.
Moreover, applying \eqref{eq:gaugekinetictransformation}
to $k$ and using \eqref{eq:gaugekineticidentity}, we find
\begin{equation}
    \langle kX,kY\rangle=\langle X,Y\rangle\,,
\end{equation}
and hence $k^\dagger=k^{-1}$.
It follows that the two dressed charges are related by
\begin{equation}
    \mathcal Q_{g'}
    =(g')^\dagger\mathcal Q
    =k^\dagger g^\dagger\mathcal Q
    =k^{-1}\mathcal Q_g\,.
\end{equation}
Since $k^{-1}$ also preserves the Jordan eigenvalues,
$\mathcal Q_g$ and $\mathcal Q_{g'}$ have identical
eigenvalues.

Motivated by the extremality bound of the STU model
in \eqref{eq:2derextboundabs}, we now introduce the function
\begin{equation}
    W(h,\mathcal Q)
    \equiv\operatorname{Tr}_J|\mathcal Q_g|
    =\sum_{i=1}^3|\lambda_i(\mathcal Q_g)|\,,
\end{equation}
which is independent of the choice of $g$ with $ge=h$.
For $X\in J$, the elements $|X|$ and $\operatorname{sgn}(X)$ are
defined by applying the absolute value and the sign function to the
eigenvalues of $X$, with $\operatorname{sgn}(0)=0$.
Let $\nabla W$ denote the gradient of $W$ on the scalar
manifold $\mathcal M_{\mathrm V}$ with respect to the
metric $G_{xy}$, and let $\|\cdot\|_G$ denote the
corresponding norm,
\begin{equation}
    (\nabla W)^x\equiv G^{xy}\partial_y W\,,
    \qquad
    \|v\|_G^2\equiv G_{xy}v^xv^y\,.
\end{equation}
The key observation is that $W$ satisfies
\begin{equation}
    V_{\mathrm{BH}}
    =\frac{1}{3}W^2+\|\nabla W\|_G^2\,.
    \label{eq:jc-W}
\end{equation}

For the derivation of the extremality bound, we restrict
ourselves to charges satisfying $\det_J\mathcal Q\neq0$.
Singular charge directions will be included in the
extremality region by continuity.
To prove \eqref{eq:jc-W}, observe that the dressed charge
is also invertible, since we may choose $g=D_h$ in
\eqref{eq:jc-quadratic}.
Every tangent vector at $h$ can be written as $gv$ with
$\operatorname{Tr}_J v=0$.
Choose a curve $y(t)$ in $\mathcal M_{\mathrm V}$ with
$y(0)=e$ and $y'(0)=v$. Along $h(t)=g y(t)$ we may choose
$g(t)=gD_{y(t)}$, since $g(t)e=h(t)$ and $g(0)=g$.
Using self-adjointness of $D_{y(t)}$ and expanding
\eqref{eq:jc-quadratic} to first order, we find
\begin{equation}
    \mathcal Q_{g(t)}
    =D_{y(t)}\mathcal Q_g
    =\mathcal Q_g+t\,v\circ\mathcal Q_g+\mathcal O(t^2)\,.
\end{equation}
Differentiating the trace of the absolute value gives
\begin{equation}
    \left.\frac{dW(h(t),\mathcal Q)}{dt}\right|_{t=0}
    =\langle\operatorname{sgn}(\mathcal Q_g),v\circ\mathcal Q_g\rangle
    =\langle|\mathcal Q_g|,v\rangle\,,
\end{equation}
where we used $\langle X,Y\circ Z\rangle=\langle X\circ Y,Z\rangle$.
The derivative is well-defined even for repeated eigenvalues, since
the spectrum is separated from zero.
By \eqref{eq:gaugekinetictransformation} and
\eqref{eq:gaugekineticidentity}, $g$ maps the traceless subspace
isometrically onto the tangent space at $h$. Projecting
$|\mathcal Q_g|$ onto this subspace, we obtain
\begin{equation}
    (\nabla W)^x\partial_x h
    =g\left(|\mathcal Q_g|-\frac{W}{3}e\right)\,.
    \label{eq:jc-gradient}
\end{equation}
Taking the squared norm and using $\langle e,e\rangle=3$ 
proves \eqref{eq:jc-W}.

We now use \eqref{eq:jc-W} to derive the extremality bound.
For this purpose, it is convenient to reduce the equations
of motion to a one-dimensional effective system along
the radial direction, following the FGK formalism
\cite{Meessen:2011bd,Meessen:2011aa}.
For static, spherically symmetric extremal black holes
in five dimensions, the metric can be written in isotropic
coordinates as~\cite{Meessen:2011bd}
\begin{equation}
    ds^2=-e^{2U(r)}dt^2
    +e^{-U(r)}\left(dr^2+r^2d\Omega_3^2\right)\,,
\end{equation}
where the scalar fields $\phi^x$ and the electrostatic
potentials $A_t^I$ depend only on $r$.
We introduce a new radial coordinate
\begin{equation}
    \tau\equiv\frac{4G_N}{\pi r^2}\,,
\end{equation}
such that spatial infinity and the event horizon correspond
to $\tau=0$ and $\tau\to\infty$, respectively.
With our choice of radial coordinate, the asymptotic expansion
$g_{tt}=-1+8G_N M/(3\pi r^2)+\mathcal O(r^{-4})$ gives
\begin{equation}
    U(\tau)=-\frac{M}{3}\tau+\mathcal O(\tau^2)\,.
\end{equation}

In this metric, the flux relation \eqref{eq:jc-flux} gives
\begin{equation}
    \dot A_t^I=e^{2U}A^{IJ}(h)Q_J\,,
\end{equation}
where a dot denotes differentiation with respect to $\tau$.
For example, in the ungauged extremal STU solution,
\eqref{eq:2dersol} gives $A_t^I=Q_I\tau/(1+|Q_I|\tau)$
up to a constant, in agreement with this sign.
At fixed electric charges, the equations for $U$ and $\phi^x$
follow from the effective radial
Lagrangian~\cite{Meessen:2011bd,Meessen:2011aa}%
\footnote{In the conventions of~\cite{Meessen:2011bd},
$4G_N/\pi=3$. Our variables are related to theirs by
$A_{IJ}=3a_{IJ}$, $G_{xy}=g_{xy}$, $Q_I=q_I$,
$\tau=3\rho$, and $V_{\mathrm{BH}}=-V_{\mathrm{bh}}/3$.
The positive sign of the potential in the radial
Lagrangian follows from a Legendre transform with
respect to the electric potentials at fixed charges.}
\begin{equation}
    \mathcal L_{\mathrm{rad}}
    =3\dot U^2+G_{xy}\dot\phi^x\dot\phi^y
    +e^{2U}V_{\mathrm{BH}}(h,\mathcal Q)\,.
    \label{eq:jc-radial}
\end{equation}
In addition, the radial component of the Einstein equations
imposes the Hamiltonian constraint, which in the extremal
limit takes the form
\begin{equation}
    3\dot U^2+G_{xy}\dot\phi^x\dot\phi^y
    -e^{2U}V_{\mathrm{BH}}(h,\mathcal Q)=0\,.
    \label{eq:jc-constraint}
\end{equation}

Using \eqref{eq:jc-W}, we can rewrite the radial
Lagrangian as a sum of squares and a total derivative,
\begin{equation}
    \mathcal L_{\mathrm{rad}}
    =3\left(\dot U+\frac{e^U}{3}W\right)^2
    +\left\|\dot\phi+e^U\nabla W\right\|_G^2
    -2\frac{d}{d\tau}\left(e^U W\right)\,.
    \label{eq:jc-squares}
\end{equation}
On the other hand, the equation of motion for $U$ gives
\begin{equation}
    3\ddot U=e^{2U}V_{\mathrm{BH}}\,.
\end{equation}
Together with the Hamiltonian constraint
\eqref{eq:jc-constraint}, this implies that
\begin{equation}
    \mathcal L_{\mathrm{rad}}
    =2e^{2U}V_{\mathrm{BH}}
    =6\ddot U
\end{equation}
on-shell.
At a regular extremal horizon, $e^U$ vanishes while the
scalar fields approach finite values in $\mathcal M_{\mathrm V}$.
Consequently, both $W$ and $V_{\mathrm{BH}}$ remain finite,
and the Hamiltonian constraint implies that
$\dot U\to0$ as $\tau\to\infty$.
At spatial infinity, we have $U(0)=0$,
$\dot U(0)=-M/3$, and $h_\infty=e$.
Integrating \eqref{eq:jc-squares} from spatial infinity
to the horizon and using the non-negativity of the two
squared terms, we obtain
\begin{equation}
    \begin{aligned}
        2M
        &=6\left[\dot U\right]_0^\infty
        =\int_0^\infty\mathcal L_{\mathrm{rad}}\,d\tau\geq -2\left[e^U W\right]_0^\infty
        =2W(e,\mathcal Q)
        =2\sum_{i=1}^3|\lambda_i(\mathcal Q)|\,.
    \end{aligned}
    \label{eq:jc-lower}
\end{equation}

It remains to show that the lower bound in
\eqref{eq:jc-lower} can be saturated for every charge
with $\det_J\mathcal Q\neq0$, regardless of the signs
of its Jordan eigenvalues.
Equality holds if and only if both squares in
\eqref{eq:jc-squares} vanish along the entire radial flow,
\begin{equation}
    \dot U=-\frac{1}{3}e^U W\,,
    \qquad
    \dot\phi^x=-e^U G^{xy}\partial_y W\,.
    \label{eq:jc-flow}
\end{equation}
Any solution of these first-order equations satisfies the
second-order equations of motion, since the first variation
of each squared term vanishes on such a solution.
The Hamiltonian constraint \eqref{eq:jc-constraint} then
follows from \eqref{eq:jc-W}.
For a given charge $\mathcal Q$, let us choose a Jordan frame
in which $\mathcal Q$ is diagonal and consider a scalar profile
in the same frame,
\begin{equation}
    \mathcal Q=\sum_{i=1}^3\lambda_i E_i\,,
    \qquad
    h(\tau)=\sum_{i=1}^3 h_i(\tau)E_i\,,
    \qquad
    h_1h_2h_3=1\,,
\end{equation}
where $\lambda_i\equiv\lambda_i(\mathcal Q)$.
Choosing $g=D_h$ and using $D_h E_i=h_i E_i$, we obtain
\begin{equation}
    \mathcal Q_g=\sum_{i=1}^3 h_i\lambda_i E_i\,,
    \qquad
    W=\sum_{i=1}^3 h_i|\lambda_i|\,.
\end{equation}
To check the full scalar flow, we evaluate \eqref{eq:jc-gradient}
on this ansatz,
\begin{equation}
    \begin{aligned}
        (\nabla W)^x\partial_x h
        &=D_h\left(|\mathcal Q_g|-\frac{W}{3}e\right)=\sum_{i=1}^3 h_i
        \left(h_i|\lambda_i|-\frac{W}{3}\right)E_i\,.
    \end{aligned}
\end{equation}
Thus the gradient is tangent to the diagonal submanifold.
It follows that the scalar equations in \eqref{eq:jc-flow}
reduce to
\begin{equation}
    \frac{d}{d\tau}\log h_i
    =-e^U\left(h_i|\lambda_i|-\frac{W}{3}\right).
\end{equation}
Combining these equations with the equation for $U$, we find
\begin{equation}
    \frac{d}{d\tau}\left(\frac{e^{-U}}{h_i}\right)
    =|\lambda_i|\,.
\end{equation}
The boundary conditions $U(0)=0$ and $h(0)=e$ then give
\begin{equation}
    H_i(\tau)\equiv\frac{e^{-U}}{h_i}
    =1+|\lambda_i|\tau\,.
\end{equation}
Using $h_1h_2h_3=1$, we obtain the explicit solution
\begin{equation}
    e^{-U}=(H_1H_2H_3)^{1/3}\,,
    \qquad
    h_i=\frac{(H_1H_2H_3)^{1/3}}{H_i}\,.
    \label{eq:jc-solution}
\end{equation}

The functions $H_i$ are positive throughout the exterior.
For $\det_J\mathcal Q\neq0$, the scalars approach the attractor values
\begin{equation}
    h_{i,*}=\lim_{\tau\to\infty}h_i(\tau)
    =\frac{|\lambda_1\lambda_2\lambda_3|^{1/3}}{|\lambda_i|}\,.
\end{equation}
Thus the three eigenvalues of the dressed charge have equal
absolute values at the horizon, so $\nabla W=0$ there.
Moreover, the squared radius of the horizon is finite and positive,
\begin{equation}
    \lim_{r\to 0}r^2 e^{-U}
    =\frac{4G_N}{\pi}|\lambda_1\lambda_2\lambda_3|^{1/3}\,.
\end{equation}
Evaluating the ADM mass of \eqref{eq:jc-solution} at spatial
infinity, we find that the solution saturates
\eqref{eq:jc-lower}. We therefore conclude that
\begin{equation}
    M_{\mathrm{ext}}^{\mathrm{flat}}(\mathcal Q)
    =-3\dot U(0)
    =\sum_{i=1}^3|\lambda_i(\mathcal Q)|
    =\operatorname{Tr}_J|\mathcal Q| \,.
    \label{eq:jc-mass}
\end{equation}
For the STU model, \eqref{eq:jc-mass} reduces to
$M_{\mathrm{ext}}^{\mathrm{flat}}=|Q_1|+|Q_2|+|Q_3|$, in agreement
with \eqref{eq:2derextboundabs} and \cite{Meessen:2012su}.
For a general $J$, the regular solution saturates the BPS mass
bound if all eigenvalues have the same sign. When both signs
are present, the extremal mass strictly exceeds the BPS bound.
We include directions with $\det_J\mathcal Q=0$ in the limiting
extremality region by continuity. We do not assume a regular
horizon of nonzero area in these directions.

We can now formulate the convex hull condition in AdS$_5$.
As discussed above, the outermost extremality bound is
reached in the small black hole limit and is therefore
determined by the flat-space mass formula \eqref{eq:jc-mass}.
Writing $Z=\mathcal Q/M$, the resulting extremality region is
\begin{equation}
    \mathcal C_{\mathrm{ext}}
    =\left\{Z\in J\,\big|\,\operatorname{Tr}_J|Z|\leq 1\right\}.
\end{equation}
On the positive cone, the extremality condition reduces to
$\operatorname{Tr}_J Z=\langle Z,e\rangle=1$.
Using the self-duality of $J_+$, we can thus write the
positive part of the extremal surface as
\begin{equation}
    B_J\equiv
    \left\{Z\in J_+^*\,\big|\,\langle Z,e\rangle=1\right\}.
\end{equation}
The entire extremality region can be recovered from $B_J$
and its charge conjugate,
\begin{equation}
    \mathcal C_{\mathrm{ext}}
    =\operatorname{conv}\bigl(B_J\cup(-B_J)\bigr)\,.
    \label{eq:jc-region}
\end{equation}

To see this, consider any $Z$ on the boundary of
$\mathcal C_{\mathrm{ext}}$. Its spectral decomposition gives
\begin{equation}
    Z=\sum_{i=1}^3|\lambda_i(Z)|
    \operatorname{sgn}(\lambda_i(Z))E_i\,,
    \qquad
    \sum_{i=1}^3|\lambda_i(Z)|=1\,.
\end{equation}
Omitting terms of zero weight, every signed frame element in this
sum belongs to $B_J$ or $-B_J$, since $E_i\in J_+$ and
$\operatorname{Tr}_J E_i=1$.
Thus every boundary point is a convex combination of elements
of $B_J$ and $-B_J$. The origin also belongs to their convex
hull, which therefore contains all of $\mathcal C_{\mathrm{ext}}$.
Conversely, let $Z$ belong to this convex hull and set
$S=\operatorname{sgn}(Z)$, with $\operatorname{sgn}(0)=0$.
Since $e\pm S\in J_+$, every $Y\in B_J$ satisfies
$|\langle Y,S\rangle|\leq 1$.
This inequality extends to $-B_J$ and hence to the entire
convex hull. In particular,
\begin{equation}
    \operatorname{Tr}_J|Z|=\langle Z,S\rangle\leq 1\,,
\end{equation}
which proves \eqref{eq:jc-region}.
For the STU model, $B_J$ is the triangle with vertices
$(1,0,0)$, $(0,1,0)$, and $(0,0,1)$.
Together with its charge conjugate, it generates the
octahedron $|Z_1|+|Z_2|+|Z_3|\leq 1$.

It is instructive to compare the extremality region
with the unit ball in charge-to-mass space.
Since $\langle e,e\rangle=3$, we normalize the metric
on the space of generators by $A_{IJ}(e)/3$ so that
the graviphoton direction has unit norm.
The corresponding unit ball in the dual charge space
is given by
\begin{equation}
    B_1\equiv
    \left\{Z\in J\,\big|\,3\langle Z,Z\rangle\leq1\right\}\,.
\end{equation}
By the Cauchy--Schwarz inequality, we have
\begin{equation}
    \left(\operatorname{Tr}_J|Z|\right)^2
    =\left(\sum_{i=1}^3|\lambda_i(Z)|\right)^2
    \leq3\sum_{i=1}^3\lambda_i(Z)^2
    =3\langle Z,Z\rangle\,.
\end{equation}
It immediately follows that
\begin{equation}
    B_1\subseteq\mathcal C_{\mathrm{ext}}\,.
    \label{eq:jc-ball}
\end{equation}
Moreover, the boundaries of the two regions touch
precisely at the points satisfying
\begin{equation}
    |\lambda_1(Z)|=|\lambda_2(Z)|=|\lambda_3(Z)|
    =\frac13\,,
\end{equation}
or equivalently, $Z^2=e/9$.
For the STU model, these are the centers of the eight
triangular faces of the octahedron.

To formulate the WGC in global AdS, we use the energies
of states above the AdS vacuum, as in
Sec.~\ref{sssec:holographicwgc}.
Let $\mathcal S$ denote the set of charged states entering
the WGC, including their charge conjugates.
For a state $a$ with charge $q_a$ and global energy
$m_a>0$, we define $z_a=q_a/m_a$.
The convex hull condition~\cite{Cheung:2014vva} then reads
\begin{equation}
    B_1\subseteq
    \mathcal C_{\mathrm{ext}}
    =\operatorname{conv}\bigl(B_J\cup(-B_J)\bigr)
    \subseteq
    \operatorname{conv}\{z_a\mid a\in\mathcal S\}\,.
    \label{eq:jc-chc}
\end{equation}
Here and below, $\operatorname{conv}$ denotes the set of
finite convex combinations.
We assume that the convex hull of the charge-to-mass
vectors of the states in $\mathcal S$ is compact.
The first inclusion follows from the classical
extremality bound, while the second constitutes the
WGC constraint on the spectrum.

Consider an arbitrary linear combination $X$ of the Cartan generators.
Choosing a Jordan frame in which $X$ is diagonal, we have
\begin{equation}
    \langle Z,X\rangle
    =\sum_{i=1}^3\lambda_i(X)\langle Z,E_i\rangle\,.
\end{equation}
For $Z\in B_J$, the coefficients $\langle Z,E_i\rangle$
are nonnegative and sum to one. Thus $\langle Z,X\rangle$
is a weighted average of the eigenvalues of $X$, and each
eigenvalue is attained by taking $Z=E_i$.
Including the charge conjugate region, we obtain
\begin{equation}
    \max_{Z\in\mathcal C_{\mathrm{ext}}}\langle Z,X\rangle
    =\max_i|\lambda_i(X)|\,.
    \label{eq:jc-support}
\end{equation}
It follows from \eqref{eq:jc-chc} that
\begin{equation}
    \displaystyle
    \max_{a\in\mathcal S}\frac{|q_{aI}X^I|}{m_a}
    \geq\max_i|\lambda_i(X)|
    \qquad\text{for every }X\in J\,,
    \label{eq:jc-direction}
\end{equation}
where the $\lambda_i(X)$ are the three roots of \eqref{eq:jc-roots}.
The cubic polynomial and the AdS vacuum thus fix the required
projection in every direction.

The significance of \eqref{eq:jc-region} is that the part of the
limiting surface that saturates the BPS bound, together with its
charge conjugate, generates the entire region, including its
non-BPS boundary. To see what this implies for the AdS spectrum,
let $R_a$ be the superconformal R-charge, normalized so that the
supercharges have unit R-charge in magnitude. The graviphoton
direction is $e$, and its normalization gives
$R_a=(2\ell_{\mathrm{AdS}}/3)\langle q_a,e\rangle$
\cite{Barnes:2005bw}.
Positivity of the supercharge anticommutators, summed over
spinor indices to cancel the angular momentum terms, gives
$\ell_{\mathrm{AdS}}m_a\geq 3|R_a|/2$
\cite{Rastelli:2016tbz}. Thus
\begin{equation}
    |\langle z_a,e\rangle|
    =\frac{3|R_a|}{2\ell_{\mathrm{AdS}} m_a}\leq 1\,.
    \label{eq:jc-ads-bps}
\end{equation}
If \eqref{eq:jc-chc} holds, any $Z\in B_J$ can be written as a
finite sum $Z=\sum_a p_a z_a$ with $p_a\geq0$ and $\sum_a p_a=1$.
Taking the inner product with $e$ gives
\begin{equation}
    1=\langle Z,e\rangle
    =\sum_a p_a\langle z_a,e\rangle
    \leq\sum_a p_a=1\,.
\end{equation}
Hence every state with $p_a>0$ must satisfy $\langle z_a,e\rangle=1$.
Conversely, covering $B_J$ by these states also covers $-B_J$
by charge conjugation and thus all of $\mathcal C_{\mathrm{ext}}$
by \eqref{eq:jc-region}. The convex hull condition is therefore
equivalent to
\begin{equation}
    B_J\subseteq
    \operatorname{conv}
    \left\{z_a\,\big|\,a\in\mathcal S,\ \langle z_a,e\rangle=1\right\}.
    \label{eq:jc-bps-chc}
\end{equation}

In the next subsection, we translate the convex hull
condition into constraints on the 't Hooft anomalies
and the operator spectrum of the dual SCFT.
This formulation motivates a generalization of these
constraints to holographic SCFTs beyond the Jordan
case considered here.

\subsection{Large $N$ constraints on CFT$_4$}
\label{ssec:largeNcft}

We now translate the convex hull condition into a constraint on
the operator spectrum of a 4d $\mathcal N=1$ SCFT. In the
truncations considered above, the same cubic polynomial that
determines the extremality bound also fixes the Chern--Simons
couplings of the bulk gauge fields. These couplings encode the
cubic 't Hooft anomalies of the dual currents~\cite{Barnes:2005bw,Tachikawa:2005tq}.
We can therefore express the region that the spectrum must cover
entirely in terms of CFT data.

Let $R$ denote the superconformal R-symmetry generator and let
$F_a$ span the Cartan subalgebra of the full flavor symmetry.
We consider an arbitrary linear combination $X=tR+F$, where
$F$ is a real linear combination of the $F_a$. In the truncations considered above, the holographic
dictionary identifies the space of these generators
with $J$ through a linear map $\iota$.
We fix its overall normalization by requiring
$\iota(R)=e$.
With the graviphoton normalization introduced in the
previous subsection, the bulk charge $q_{\mathcal O}$
of the state dual to an operator $\mathcal O$ satisfies
\begin{equation}
    \langle q_{\mathcal O},\iota(X)\rangle
    =\frac{3}{2\ell_{\mathrm{AdS}}}X(\mathcal O)\,.
\end{equation}
Using $\Delta_{\mathcal O}=\ell_{\mathrm{AdS}}m_{\mathcal O}$,
we therefore obtain
\begin{equation}
    z_{\mathcal O}(X)
    \equiv\langle z_{\mathcal O},\iota(X)\rangle
    =\frac{3X(\mathcal O)}{2\Delta_{\mathcal O}}\,.
    \label{eq:ln-pairing}
\end{equation}
In particular, the face $B_J$ lies in the hyperplane
$z(R)=1$. For a scalar superconformal primary
of positive dimension, saturation of the BPS bound with
positive R-charge is precisely the chiral shortening
condition~\cite{Cordova:2016emh},
\begin{equation}
    \Delta_{\mathcal O}=\frac32 R(\mathcal O)
    \qquad\Longrightarrow\qquad
    z_{\mathcal O}(tR+F)
    =t+\frac{F(\mathcal O)}{R(\mathcal O)}\,.
    \label{eq:ln-chiral}
\end{equation}
The bulk argument requires BPS saturation for every state
entering a convex combination on this face. Whether scalar
chiral primaries alone suffice to cover it is a separate
question about the spectrum.

To determine the required region, we normalize the bulk cubic
to unity at $R$. Whenever the two-derivative Chern--Simons
couplings give the leading anomalies of all the currents under
consideration, the holographic dictionary gives
\begin{equation}
    \mathcal V\bigl(\iota(X)\bigr)
    =\frac{\operatorname{Tr}X^3}{\operatorname{Tr}R^3}+o(1)
    \qquad (N\to\infty)\,.
    \label{eq:ln-dictionary}
\end{equation}
Here $\operatorname{Tr}$ denotes the anomaly trace over Weyl
fermions. All anomalies and operator charges below refer to the
interacting SCFT, with decoupled free sectors removed and any
accidental symmetries of the interacting sector included.

It is useful to keep the exact dependence on the central charges
in our choice of coordinates. We define
\begin{equation}
    \tts\equiv 3\ttc-2\tta\,,\qquad
    k_{ab}\equiv-3\operatorname{Tr}(RF_aF_b)\,,\qquad
    \widehat F_a\equiv(k^{-1/2})_{ab}F_b\,.
    \label{eq:ln-data}
\end{equation}
Writing $F=4\sqrt{\tts/3}\,x_a\widehat F_a$, we obtain
\begin{equation}
    z_{\mathcal O}(X)=t z_R+x_a z_a\,,\qquad
    z_R=\frac{3R(\mathcal O)}{2\Delta_{\mathcal O}}\,,\qquad
    z_a=\frac{\sqrt{12\tts}\,\widehat F_a(\mathcal O)}
              {\Delta_{\mathcal O}}\,.
    \label{eq:ln-coordinates}
\end{equation}
The flavor normalization agrees with that of~\cite{Cho:2023koe}.
Since $\tta/\ttc\to1$ in the Einstein gravity limit, $\tts$ and $\ttc$
give the same normalization at leading order. We keep $\tts$
to facilitate the comparison at finite $N$.

The superconformal anomaly relations give~\cite{Anselmi:1997am,Intriligator:2003jj}
\begin{equation}
    D\equiv\operatorname{Tr}R^3-\operatorname{Tr}R
    =\frac{32}{9}\tts\,,
    \qquad
    9\operatorname{Tr}(R^2F)=\operatorname{Tr}F\,.
\end{equation}
The second relation is precisely the stationarity condition of
$a$-maximization.
Motivated by this observation, we define a homogeneous
cubic polynomial $P_N$ in terms of the trial central charge,
\begin{equation}
    \begin{aligned}
        P_N(R+F)
        &\equiv 1+\frac{\tta_{\mathrm{trial}}(R+F)-\tta}{\tts}\,,\\
        \tta_{\mathrm{trial}}(R+F)
        &\equiv\frac{3}{32}\left[
        3\operatorname{Tr}(R+F)^3-\operatorname{Tr}(R+F)
        \right]\,.
    \end{aligned}
\end{equation}
By construction, $P_N(R)=1$ and $P_N$ is stationary at $R$
along every flavor direction.
Extending by homogeneity to $X=tR+F$, we obtain
\begin{equation}
    \begin{aligned}
        P_N(X)
        &=\frac{1}{D}\left(
        \operatorname{Tr}X^3-t^3\operatorname{Tr}R
        -\frac{t^2}{3}\operatorname{Tr}F\right)\\
        &=t^3-\frac{k_F}{D}\,t
        +\frac{\operatorname{Tr}F^3}{D}\\
        &=t^3-\frac32 t|x|^2
        +T_{abc,N}x_ax_bx_c\,,\\
        T_{abc,N}
        &\equiv\sqrt{12\tts}\,
        \operatorname{Tr}(\widehat F_a\widehat F_b\widehat F_c)\,.
    \end{aligned}
    \label{eq:ln-cubic}
\end{equation}
Here we used $k_F\equiv-3\operatorname{Tr}(RF^2)
=16\tts|x|^2/3$.
This expression for $P_N$ is exact at each $N$. We take the large $N$ limit at fixed
normalized coordinates $(t,x)$. In particular, the generator
$F=4\sqrt{\tts/3}\,x_a\widehat F_a$ may itself depend on $N$.
Suppose that the mixed gravitational anomalies are subleading
in these coordinates,
\begin{equation}
    \frac{\operatorname{Tr}R}{D}\to0\,,
    \qquad
    \frac{\operatorname{Tr}F}{D}\to0\,.
\end{equation}
The first condition follows from $\operatorname{Tr}R=16(\tta-\ttc)$
and $\tta/\ttc\to1$. The second must be checked for the normalized
flavor generators. In the Jordan truncations for which
\eqref{eq:ln-dictionary} holds, we then obtain
\begin{equation}
    P(X)\equiv\lim_{N\to\infty}P_N(X)
    =\lim_{N\to\infty}
    \frac{\operatorname{Tr}X^3}{\operatorname{Tr}R^3}
    =\mathcal V\bigl(\iota(X)\bigr)
    =\det_J\bigl(\iota(X)\bigr)\,.
    \label{eq:ln-matching}
\end{equation}

We can now ask which properties of the determinant have a
natural formulation for a general holographic SCFT. Consider first a fixed space of
normalized generators on which $P_N$ has a limit $P$.
In the Jordan case, the three roots of
\begin{equation}
    P(\lambda R-X)=0
    \label{eq:ln-roots}
\end{equation}
are the Jordan eigenvalues of $\iota(X)$. In particular,
they are real for every $X$. A homogeneous polynomial with
$P(R)=1$ and this property is hyperbolic with respect to $R$.
Writing $T(x)=\lim_{N\to\infty}T_{abc,N}x_ax_bx_c$, we have
\begin{equation}
    P(\lambda R-X)
    =(\lambda-t)^3-\frac32(\lambda-t)|x|^2-T(x)\,.
    \label{eq:ln-shift}
\end{equation}
The discriminant of this cubic is independent of $t$ and
is given by
\begin{equation}
    \operatorname{disc}_{\lambda}P(\lambda R-X)
    =\frac{27}{2}\left(|x|^6-2T(x)^2\right)\,.
\end{equation}
Since all three roots are real if and only if the
discriminant is nonnegative, hyperbolicity is equivalent
to $2T(x)^2\leq |x|^6$ for every $x$.

We conjecture that the cubic polynomial $P$ of every
4d holographic $\mathcal N=1$ SCFT is hyperbolic
with respect to the superconformal R-symmetry in
the large $N$ limit, irrespective of whether a
consistent truncation retaining all massless Cartan
gauge fields exists.
In terms of the 't Hooft anomalies, our first
conjecture reads
\begin{equation}
    \boxed{
    24(3\ttc-2\tta)\left(\operatorname{Tr}F^3\right)^2
    \leq k_F^3\,.}
    \label{eq:ln-hyperbolicity}
\end{equation}
The inequality is understood to hold at leading order
in the large $N$ limit, uniformly over all linear
combinations $F$ of the flavor Cartan generators.
In particular, the direction of $F$ may vary with $N$.

Assuming the first conjecture, we order the three roots of
\eqref{eq:ln-roots} as
$\lambda_1(X)\leq\lambda_2(X)\leq\lambda_3(X)$.
These roots generalize the Jordan eigenvalues. The analogue
of the positive cone $J_+$ is the closed hyperbolicity
cone~\cite{Raetzel:2010je}
\begin{equation}
    K_P\equiv
    \left\{X\,\big|\,\lambda_i(X)\geq0
    \quad\text{for all }i\right\}\,.
    \label{eq:ln-cone}
\end{equation}
This is a convex cone with $R$ in its interior. For a charge
vector $z=(z_R,z_a)$, we write $z(X)=t z_R+x_a z_a$.
In particular, $z(R)=z_R$. The dual cone in charge space is
\begin{equation}
    K_P^*\equiv
    \left\{z\,\big|\,z(X)\geq0
    \quad\text{for all }X\in K_P\right\}\,.
\end{equation}
Following the construction in the previous subsection, we define
\begin{equation}
    B_P\equiv
    \left\{z\in K_P^*\,\big|\,z(R)=1\right\}\,,
\end{equation}
and
\begin{equation}
    \mathcal C_{\mathrm{anomaly}}
    \equiv\operatorname{conv}\bigl(B_P\cup(-B_P)\bigr)\,.
    \label{eq:ln-region}
\end{equation}
By construction, $\mathcal C_{\mathrm{anomaly}}$ is
determined entirely by the anomaly coefficients of the
SCFT. In particular, when $P(X)=\det_J(\iota(X))$,
it reproduces the extremality region
$\mathcal C_{\mathrm{ext}}$ obtained from the
supergravity analysis.

The roots determine the range of charges required in every
direction. Indeed, the roots associated with $bR-X$ are
$b-\lambda_i(X)$. Moreover, $K_P$ is a closed convex cone
and every nonzero element of $K_P^*$ is a positive multiple
of an element of $B_P$, since $R$ lies in the interior of $K_P$.
It follows that
\begin{equation}
    b\geq\lambda_3(X)
    \quad\Longleftrightarrow\quad bR-X\in K_P
    \quad\Longleftrightarrow\quad
    z(X)\leq b\quad\text{for all }z\in B_P\,.
\end{equation}
Applying the same argument to $-X$, we obtain
\begin{equation}
    \min_{z\in B_P}z(X)=\lambda_1(X)\,,
    \qquad
    \max_{z\in B_P}z(X)=\lambda_3(X)\,.
    \label{eq:ln-endpoints}
\end{equation}
Including the charge conjugate region, we therefore find
\begin{equation}
    \max_{z\in\mathcal C_{\mathrm{anomaly}}}z(X)
    =\max_i|\lambda_i(X)|\,.
    \label{eq:ln-support}
\end{equation}

The inclusion of the unit ball also extends beyond the
Jordan case. Comparing coefficients in \eqref{eq:ln-shift},
we find
\begin{equation}
    \sum_{i=1}^3\lambda_i(X)=3t\,,
    \qquad
    \sum_{i<j}\lambda_i(X)\lambda_j(X)
    =3t^2-\frac32|x|^2\,,
\end{equation}
and hence
\begin{equation}
    \frac13\sum_{i=1}^3\lambda_i(X)^2=t^2+|x|^2\,.
\end{equation}
In the Jordan case, the left hand side is precisely
$\operatorname{Tr}_J(\iota(X)^2)/3$, in agreement with
the normalization of the metric introduced in the
previous subsection.
It follows that
\begin{equation}
    \begin{aligned}
        \max_{z\in\mathcal C_{\mathrm{anomaly}}}z(X)
        &=\max_i|\lambda_i(X)|
        \geq\left(\frac13\sum_{i=1}^3\lambda_i(X)^2\right)^{1/2}=\sqrt{t^2+|x|^2}=\max_{z\in B_1}z(X)\,,
    \end{aligned}
    \label{eq:ln-ball-bound}
\end{equation}
where $B_1$ denotes the unit ball in the space of
normalized charge-to-dimension ratios $(z_R,z_a)$.
Since this inequality holds for arbitrary $X$, we
conclude that
\begin{equation}
    B_1\subseteq\mathcal C_{\mathrm{anomaly}}\,.
    \label{eq:ln-ball}
\end{equation}
For a unit direction $X=(t,x)$, the unique maximizer on
$B_1$ is the point $z=(t,x)$ in the dual coordinates.
At a common boundary point, the two regions share the
supporting hyperplane of the ball. Thus their boundaries
touch at $z=(t,x)$ exactly when \eqref{eq:ln-ball-bound}
is saturated, or equivalently, when
\begin{equation}
    |\lambda_1(X)|=|\lambda_2(X)|=|\lambda_3(X)|\,.
    \label{eq:ln-contact}
\end{equation}
In particular, since $P(\lambda R-R)=(\lambda-1)^3$,
the two boundaries always touch at $(z_R,z_a)=(\pm1,0)$.

Additional points of contact exist if and only if the bound
\eqref{eq:ln-hyperbolicity} is saturated at leading order for
some nonzero $F$. Indeed, saturation means that the cubic
$P(\lambda R-F)$ has a repeated root. Since its roots sum to
zero, they are $u,u,-2u$ with $u\ne0$. For $X=F+(u/2)R$ the
roots are then $3u/2,3u/2,-3u/2$, as required by
\eqref{eq:ln-contact}. Conversely, for $x\ne0$ the three
roots cannot all coincide, since their squared deviations
from $t$ sum to $3|x|^2$. Equal absolute values thus require
mixed signs and a repeated root. The discriminant is
independent of $t$, so the bound is saturated for $F$.
At such a contact, normalizing $t^2+|x|^2=1$ gives
$|\lambda_i(X)|=1$ for all $i$, and hence
\begin{equation}
    z_R=t=\frac13\sum_{i=1}^3\lambda_i(X)
    =\pm\frac13\,.
\end{equation}

We now turn to the spectrum. The bulk argument motivates
focusing on states that saturate the BPS bound. For scalar
primaries, chiral shortening places the normalized charge
vectors on $z_R=1$ and their conjugates on $z_R=-1$.
Let $\chi_N$ denote the set of all gauge-invariant scalar
chiral primaries $\mathcal O$ with $\Delta_{\mathcal O}>0$.
We define
\begin{equation}
    \mathcal C_{\chi,N}^{+}
    \equiv\operatorname{conv}
    \left\{z_{\mathcal O}\,\big|\,
    \mathcal O\in\chi_N\right\}\,,
\end{equation}
where we take the convex hull before the large $N$ limit
to include operators whose dimensions grow with $N$.
We first assume that these hulls have a compact limit
$\mathcal C_\chi^+$. The uniform formulation given below
also applies without this assumption.
Adding the anti-chiral primaries gives
\begin{equation}
    \mathcal C_\chi\equiv
    \operatorname{conv}\bigl(
    \mathcal C_\chi^+\cup(-\mathcal C_\chi^+)\bigr)\,.
    \label{eq:ln-chiral-hull}
\end{equation}

Our second conjecture is that, in the large $N$ limit
of every 4d holographic $\mathcal N=1$ SCFT, the convex
hull of the normalized charge-to-dimension vectors of
scalar chiral and anti-chiral primaries contains the
entire anomaly region.
Together with \eqref{eq:ln-ball}, this gives
\begin{equation}
    \boxed{
    B_1\subseteq
    \mathcal C_{\mathrm{anomaly}}
    \subseteq\mathcal C_\chi\,.}
    \label{eq:ln-hull}
\end{equation}
Here $\mathcal C_{\mathrm{anomaly}}
=\operatorname{conv}(B_P\cup(-B_P))$, where $B_P$ is
the compact convex set on $z_R=1$ whose projection
along each flavor generator $F$ is the interval
$[\lambda_1(F),\lambda_3(F)]$.
The $\lambda_i(F)$ are the three ordered roots of
\begin{equation}
    \lambda^3-\frac{9}{32(3\ttc-2\tta)}
    \left(k_F\lambda+\operatorname{Tr}F^3\right)=0\,,
    \qquad k_F=-3\operatorname{Tr}(RF^2)\,,
\end{equation}
evaluated in the large $N$ limit.
The first inclusion follows from hyperbolicity alone,
while the second imposes a nontrivial constraint on
the spectrum of chiral primaries.

Since a convex combination can reach $z_R=1$ only if
every term of nonzero weight lies on that hyperplane,
charge conjugation implies that our second conjecture
is equivalent to
\begin{equation}
    B_P\subseteq\mathcal C_\chi^+\,.
    \label{eq:ln-positive-inclusion}
\end{equation}
Since both sets lie on the hyperplane $z_R=1$,
it suffices to compare their projections along flavor
directions. Using \eqref{eq:ln-endpoints}, we therefore
conclude that this inclusion is equivalent to requiring
\begin{equation}
    \min_{z\in\mathcal C_\chi^+}z(F)
    \leq\lambda_1(F)\,,
    \qquad
    \max_{z\in\mathcal C_\chi^+}z(F)
    \geq\lambda_3(F)
    \label{eq:ln-flavor-endpoints}
\end{equation}
for every flavor generator $F$.%
\footnote{When the flavor rank grows with $N$ or the chiral
hulls have no compact limit, we take the following uniform
endpoint condition as the statement of the second conjecture.
Along any subsequence and any unit directions $x_N$ for which
$T_{abc,N}x_{N,a}x_{N,b}x_{N,c}\to T_*$, let
$\lambda_1^*,\lambda_3^*$ be the smallest and largest roots
of $\lambda^3-\tfrac32\lambda-T_*=0$. For every $\epsilon>0$
and all sufficiently large $N$ on this subsequence, the chiral
spectrum must contain a projection along $x_N$ at most
$\lambda_1^*+\epsilon$ and one at least $\lambda_3^*-\epsilon$.}
For a scalar chiral primary $\mathcal O$, we have
\begin{equation}
    z_{\mathcal O}(F)
    =\frac{3F(\mathcal O)}{2\Delta_{\mathcal O}}
    =\frac{F(\mathcal O)}{R(\mathcal O)}\,.
\end{equation}
Thus the conjecture constrains the two extremes of
$F(\mathcal O)/R(\mathcal O)$ separately.
The roots for $F$ have zero sum and product $T(x)$.
For $T(x)>0$, two roots are negative and the third is
positive, so $\lambda_3(F)>|\lambda_1(F)|$.
For $T(x)<0$ the inequality is reversed.
The sign of the cubic anomaly therefore determines which
sign of the flavor charge is subject to the stronger bound.

It is instructive to compare our proposal with the conjecture of~\cite{Cho:2023koe}. The latter was proposed for
general 4d $\mathcal N=1$ SCFTs with non-R flavor symmetries
and requires the unit ball in flavor space to be covered
by the convex hull of normalized flavor charge-to-dimension
vectors. Our proposal applies to the large $N$ limit of
holographic SCFTs.

To compare the two, we project our second inclusion onto
flavor space. A chiral primary and its anti-chiral conjugate
then give opposite vectors. The projection of our conjecture
is therefore equivalent to
\begin{equation}
    \max_{z\in\mathcal C_\chi^+}|z(F)|
    \geq\max_i|\lambda_i(F)|
\end{equation}
for every $F$. This single inequality loses the distinction
between the two signs in \eqref{eq:ln-flavor-endpoints}.
A sufficiently large positive charge can now compensate
for a missing negative charge in the chiral spectrum.

Even this projected condition is stronger than the unit
ball condition of~\cite{Cho:2023koe}. To see this, take
$|x|=1$. Since $\max_i|\lambda_i(F)|$ is invariant under
$F\to-F$, we may choose the sign of $F$ so that $T(x)\geq0$.
Then
\begin{equation}
    P\left(\sqrt{\frac32}R-F\right)
    =-T(x)\leq0\,,
\end{equation}
so $\lambda_3(F)\geq\sqrt{3/2}$ for this choice of sign.
Thus $\max_i|\lambda_i(F)|\geq\sqrt{3/2}$ in every unit
flavor direction, and hence
\begin{equation}
    B_{\sqrt{3/2}}^{\mathrm{flavor}}
    \subseteq
    \operatorname{proj}_F\mathcal C_{\mathrm{anomaly}}
    \subseteq
    \operatorname{proj}_F\mathcal C_\chi\,,
    \label{eq:ln-flavor-ball}
\end{equation}
where $\operatorname{proj}_F$ denotes the projection
onto the flavor charge space and
$B_r^{\mathrm{flavor}}$ denotes the ball of radius $r$
centered at the origin in this space.

Thus, within its domain of applicability, our proposal
strengthens the conjecture of~\cite{Cho:2023koe} in three
respects. It increases the required radius from $1$ to
$\sqrt{3/2}$, restricts the spectrum to scalar chiral and
anti-chiral primaries, and imposes additional constraints
involving the R-charge. These stronger constraints may
reflect the emergence of a weakly coupled Einstein gravity
dual at large $N$.

To see why the restriction to holographic SCFTs matters,
consider 4d $\mathcal N=1$ $SO(N)$ SQCD with $N_f$ chiral
multiplets $Q_i$ in the vector representation and vanishing
superpotential~\cite{Intriligator:1995id}. We take the
Veneziano limit with $\nu\equiv N_f/(N-2)$ fixed in the range
$2<\nu<3$ and choose $N_f$ to be a multiple of four.
At the interacting fixed point~\cite{Intriligator:1995id,Cho:2023koe},
\begin{equation}
    R_Q=1-\frac{1}{\nu}\,,\qquad
    3\ttc-2\tta=\frac{9N(N-2)}{32}
    \left(1-\frac{1}{\nu^2}\right)\,,
    \qquad
    \ttc-\tta=\frac{N(N-3)}{32}\,.
    \label{eq:ln-SO-data}
\end{equation}
Since $\ttc-\tta$ is of the same order as $\ttc$, this family lies
outside the Einstein gravity limit considered here.

For any nonzero Cartan generator
$F=\operatorname{diag}(q_1,\ldots,q_{N_f})$ of $SU(N_f)$,
with $\sum_i q_i=0$, the anomaly coefficients are
\begin{equation}
    k_F=\frac{3N}{\nu}\sum_i q_i^2\,,\qquad
    \operatorname{Tr}F^3=N\sum_i q_i^3\,.
\end{equation}
Taking $F$ to consist of repeated diagonal blocks
$\operatorname{diag}(1,1,1,-3)$ gives $k_F=9N(N-2)$ and
$\operatorname{Tr}F^3=-6NN_f$. Hence
\begin{equation}
    \frac{24(3\ttc-2\tta)(\operatorname{Tr}F^3)^2}{k_F^3}
    =\frac{\nu^2-1}{3}>1\,.
    \label{eq:ln-SO-cubic}
\end{equation}
The violation of the hyperbolicity bound thus persists
in the strict large $N$ limit.

Since the full cubic fails the hyperbolicity test,
$\mathcal C_{\mathrm{anomaly}}$ is undefined and we cannot
test the second inclusion independently. We can still ask
whether the projected chiral hull contains the ball of
radius $\sqrt{3/2}$ predicted by \eqref{eq:ln-flavor-ball}.
As observed in~\cite{Cho:2023koe}, for any $F$ one can choose
a meson $M_{ii}=Q_i\cdot Q_i$ with $|q_i|=q_{\max}$, where
$q_{\max}\equiv\max_j|q_j|$. This meson has absolute flavor
charge $2q_{\max}$ and dimension $3R_Q$.
In fact, it maximizes $|F(\mathcal O)|/\Delta_{\mathcal O}$
among scalar chiral primaries in the standard SQCD chiral
ring. Each quark contributes at most $q_{\max}$ in absolute
charge and carries R-charge $R_Q$, while the gauge field
strength is flavor neutral and carries positive
R-charge~\cite{Intriligator:1995id}.
It follows that
\begin{equation}
    \frac{12(3\ttc-2\tta)}{k_F}
    \left(\max_{\mathcal O\in\chi_N}
    \frac{|F(\mathcal O)|}{\Delta_{\mathcal O}}\right)^2
    =\frac{\nu+1}{2(\nu-1)}
    \frac{N_f q_{\max}^2}{\sum_i q_i^2}\,.
    \label{eq:ln-SO-projection}
\end{equation}
The last factor is at least one, with equality for
$q_i=(-1)^i$. Let $r_{\chi,N}$ be the radius of the
largest ball centered at the origin in the flavor projection
of the scalar chiral and anti-chiral hull at each $N$.
Minimizing \eqref{eq:ln-SO-projection} over all nonzero $F$
therefore gives
\begin{equation}
    1<r_{\chi,N}^2=\frac{\nu+1}{2(\nu-1)}<\frac32\,.
    \label{eq:ln-SO-radius}
\end{equation}
It is worth noting that the flavor direction minimizing
\eqref{eq:ln-SO-projection} satisfies
$\operatorname{Tr}F^3=0$.
Normalizing this generator so that $|x|=1$, we obtain
\begin{equation}
    P_N(\lambda R-F)
    =\lambda^3-\frac32\lambda\,.
\end{equation}
Thus the restriction of the anomaly polynomial to the
two-dimensional space spanned by $R$ and this $F$ is
hyperbolic, with extremal roots $\pm\sqrt{3/2}$.
Nevertheless, \eqref{eq:ln-SO-radius} implies that the
chiral spectrum fails to reach either endpoint.

Thus, $SO(N)$ SQCD satisfies the conjecture
of~\cite{Cho:2023koe} in every flavor direction
but violates the stronger flavor bound implied by
our conjectures, even in a direction for which the
cubic flavor anomaly vanishes.
This violation persists in the strict large $N$ limit.

We next consider a holographic example beyond the Jordan
case. The Klebanov--Witten theory~\cite{Klebanov:1998hh}
is holographically dual to type IIB string theory
on AdS$_5\times T^{1,1}$.
The theory has gauge group $SU(N)\times SU(N)$ and four
bifundamental chiral multiplets $A_1$, $A_2$, $B_1$ and
$B_2$, each carrying R-charge $1/2$.
Labeling them by $\Phi_i$ in this order, we have
\begin{equation}
    u_i\equiv X(\Phi_i)\,,\qquad
    \sum_{i=1}^4u_i=2t\qquad (X=tR+F)\,.
\end{equation}
The four $u_i$ parametrize the full Cartan subalgebra,
including the R-symmetry, the two mesonic Cartan generators
and the baryonic symmetry.

The gauginos have $X$-charge $t$ and the matter fermions
have $X$-charges $u_i-t$. We therefore find
\begin{equation}
    \begin{aligned}
        \operatorname{Tr}X
        &=2(N^2-1)t+N^2\sum_{i=1}^4(u_i-t)=-2t\,,\\
        \operatorname{Tr}X^3
        &=2(N^2-1)t^3+N^2\sum_{i=1}^4(u_i-t)^3\,.
    \end{aligned}
\end{equation}
In particular, $\operatorname{Tr}R=-2$,
$\operatorname{Tr}F=0$ and $D=3N^2/2$.
The subtraction of $t^3\operatorname{Tr}R$ in $P_N$
cancels the finite correction from the gauginos, giving
\begin{equation}
    P_N(X)=\frac23\left[2t^3+\sum_{i=1}^4(u_i-t)^3\right]
    =2\sum_{i<j<k}u_i u_j u_k\,.
    \label{eq:ln-KW-cubic}
\end{equation}
The polynomial is linear in $u_4$, with coprime coefficients
$2(u_1u_2+u_2u_3+u_3u_1)$ and $2u_1u_2u_3$. It is therefore
irreducible, whereas every cubic Jordan norm on a
four-dimensional algebra in the classification discussed
above has a linear factor.

In these coordinates $P_N=P$ at every $N$. The key
observation is that
\begin{equation}
    P_N(\lambda R-X)
    =\frac14\frac{d}{d\lambda}
    \prod_{i=1}^4(\lambda-2u_i)\,.
    \label{eq:ln-KW-roots}
\end{equation}
The quartic has four real roots $2u_i$. By Rolle's theorem,
with repeated roots counted with multiplicity, the three
roots of its derivative are real and satisfy
\begin{equation}
    2\min_i u_i\leq\lambda_1(X)\leq\lambda_2(X)
    \leq\lambda_3(X)\leq2\max_i u_i\,.
    \label{eq:ln-KW-interlacing}
\end{equation}
This verifies the first conjecture in this theory.

The four roots of the quartic have a direct physical
interpretation. The chiral baryons
$\mathcal O_i=\det\Phi_i$~\cite{Gubser:1998fp} carry
$X$-charge $Nu_i$ and R-charge $N/2$, so that
\begin{equation}
    z_{\mathcal O_i}(X)
    =\frac{X(\mathcal O_i)}{R(\mathcal O_i)}=2u_i\,.
\end{equation}
Thus the smallest and largest projections of these baryons
bound all three roots of the anomaly polynomial for every
$X$. Denoting by $B_{P_N}$ the face constructed from the
exact cubic $P_N$, we obtain
\begin{equation}
    B_{P_N}\subseteq
    \operatorname{conv}\{z_{\mathcal O_i}\mid i=1,\ldots,4\}
    \subseteq\mathcal C_{\chi,N}^+\,.
    \label{eq:ln-KW-hull}
\end{equation}
The four baryons therefore suffice to verify our second
conjecture for the full Cartan subalgebra, even though
their dimensions $\Delta_{\mathcal O_i}=3N/4$ diverge
in the large $N$ limit.

The Klebanov--Witten theory thus provides a holographic
example in which both conjectures hold beyond the
Jordan case.
Moreover, since the cubic polynomial $P$ and the normalized
baryon charges are independent of $N$ in the $u_i$
coordinates, the same argument establishes both
constraints at finite $N$.

\subsection{Towards a finite $N$ conjecture}
\label{ssec:finiteNcft}

The Klebanov--Witten example raises the question of whether
the two conjectures of Sec.~\ref{ssec:largeNcft} extend to
finite $N$ upon replacing $P$ by the exact $P_N$. Since the bulk extremality bound can receive quantum
corrections, as discussed in Sec.~\ref{ssec:hdcorrection}, it is unclear whether the exact anomalies alone
capture the change in the required charge region. We illustrate
two obstacles to this prescription.

Consider the $\mathcal N=2$ circular quiver with gauge group
$SU(N)^K$ and a bifundamental hypermultiplet on each link,
with $K,N\geq3$.
This theory is holographically dual to type IIB string
theory on AdS$_5\times S^5/\mathbb Z_K$
\cite{Aharony:2015zea}.
Choosing an $\mathcal N=1$ subalgebra, we write
\begin{equation}
    R=\frac13(r+4I_3)\,,\qquad J=r-2I_3\,,
\end{equation}
where $r$ and $I_3$ generate $U(1)_r$ and the Cartan of
$SU(2)_R$, respectively. Let $B$ assign charges $+1$ and
$-1$ to the two chiral multiplets on every link.
Under $F=J+3B$, the adjoint chirals have charge $2$ and
the two link chirals have charges $2$ and $-4$.
All these chiral multiplets have R-charge $2/3$.
Summing over the fermions, we find
\begin{equation}
    12\tts=K(3N^2-1)\,,\qquad
    k_F=4K(6N^2-1)\,,\qquad
    \operatorname{Tr}F^3=-8K(6N^2+1)\,,
    \label{eq:fn-neck-data}
\end{equation}
where $\tts=3\ttc-2\tta$ as before. Consequently,
\begin{equation}
    \frac{24\tts(\operatorname{Tr}F^3)^2}{k_F^3}
    =\frac{2(3N^2-1)(6N^2+1)^2}{(6N^2-1)^3}
    =1+\frac{1}{2N^2}+\mathcal O(N^{-4})\,.
    \label{eq:fn-neck-failure}
\end{equation}
The exact ratio exceeds unity for every $N\geq3$
and approaches unity from above as $N\to\infty$.
Thus, the direct extension of our first conjecture
to finite $N$ fails. Since $P_N$ is no longer
hyperbolic with respect to $R$, the anomaly region
$\mathcal C_{\mathrm{anomaly}}$ cannot be constructed
from $P_N$ following the prescription of
Sec.~\ref{ssec:largeNcft}.

We now ask whether our second conjecture extends to
finite $N$ in theories for which the first one does.
In such theories, the exact $P_N$
is hyperbolic with respect to $R$, and we can therefore
test the inclusion
$B_{P_N}\subseteq\mathcal C_{\chi,N}^+$.
To this end, consider a generator $X$ under which every
scalar chiral primary has nonnegative charge.
If the inclusion holds, it follows from
\eqref{eq:ln-endpoints} that
\begin{equation}
    \min_{z\in B_{P_N}}z(X)\geq0
    \quad\Longrightarrow\quad X\in K_{P_N}
    \quad\Longrightarrow\quad P_N(X)\geq0\,.
    \label{eq:fn-separator}
\end{equation}
Thus, finding such a generator with $P_N(X)<0$ suffices
to rule out the finite $N$ extension of our second
conjecture.

Consider the 4d $\mathcal N=1$ SCFT arising from D3-branes
probing an orientifold of the Calabi--Yau cone over
$F_0=\mathbb P^1\times\mathbb P^1$
\cite{Garcia-Etxebarria:2012ypj}.
The holographic dual is an orientifold of type IIB string
theory on AdS$_5\times T^{1,1}/\mathbb Z_2$ preserving
the $SU(2)\times SU(2)$ isometry.
We focus on the theory with gauge group
$SU(N-2)\times SU(N+2)$ for even $N>8$.
Let $F_1,F_2$ be the Cartan generators of the two $SU(2)$
flavor symmetries, normalized to have weights $\pm1$ on a
doublet. We write $d=N^2-4$ and $B'=dB/N$, where $B$ now
denotes the baryonic generator of~\cite{Garcia-Etxebarria:2012ypj}.
For $X=tR+bB'+f_1F_1+f_2F_2$, the fermion charges give
\begin{equation}
    \begin{aligned}
        D P_N(X)
        &=D t^3-t\left[\frac{6d^2}{N^2}b^2
        +3(N^2+8)(f_1^2+f_2^2)\right]
        +6db(f_1^2-f_2^2)\,,\\
        D&=\frac{32}{9}\tts=\frac32(N^2-16)\,.
    \end{aligned}
    \label{eq:fn-f0-cubic}
\end{equation}
At fixed $k_F$, the absolute cubic flavor anomaly is maximal
when one of the $f_i$ vanishes and the baryonic term accounts
for one third of $k_F$. Thus
\begin{equation}
    \max_{F\neq0}
    \frac{24\tts(\operatorname{Tr}F^3)^2}{k_F^3}
    =\frac{N^2(N^2-16)}{(N^2+8)^2}<1\,,
    \label{eq:fn-f0-hyperbolicity}
\end{equation}
so $P_N$ is hyperbolic.

Denote the three doublets of chiral multiplets by
$A$, $B$, and $C$, following~\cite{Garcia-Etxebarria:2012ypj}.
To construct a generator with nonnegative charges,
we require both components of $A$ and one component
of $C$ to have vanishing charge. Fixing the
coefficient of $R$ to unity and choosing the sign of $F_2$, we obtain
\begin{equation}
    X_*=R-\left(\frac12-\frac6d\right)B'
        +\left(1-\frac4N\right)F_2\,.
    \label{eq:fn-f0-generator}
\end{equation}
The resulting $X_*$-charges of the doublets
$A$, $B$, and $C$ are $(0,0)$, $(2,8/N)$, and
$(2-8/N,0)$, respectively, while the chiral
field strengths have charge one.
Every gauge-invariant
chiral operator constructed from these fields has
nonnegative $X_*$-charge.
Assuming that these operators generate the chiral ring
of the interacting SCFT, we therefore have
\begin{equation}
    z_{\mathcal O}(X_*)\geq0
    \qquad\text{for every }\mathcal O\in\chi_N\,.
\end{equation}
On the other hand, substituting \eqref{eq:fn-f0-generator}
into \eqref{eq:fn-f0-cubic} gives
\begin{equation}
    P_N(X_*)=-\frac{32(N-8)}{N^2(N+4)}<0\,.
    \label{eq:fn-f0-failure}
\end{equation}
It follows from \eqref{eq:fn-separator} that
\begin{equation}
    B_{P_N}\nsubseteq\mathcal C_{\chi,N}^+
    \qquad\text{for every even }N>8\,.
\end{equation}
Thus, under the above assumption on the chiral ring,
the direct extension of our second conjecture to finite
$N$ fails even though the first conjecture continues
to hold.
In the large $N$ limit, however, we find
\begin{equation}
    \lim_{N\to\infty}P_N(\lambda R-X_*)
    =\lambda^2(\lambda-3)\,.
\end{equation}
By \eqref{eq:ln-endpoints}, the minimum of $z(X_*)$
over $B_{P_N}$ therefore approaches zero from below.
The obstruction in this direction thus disappears
in the large $N$ limit.

The two examples show that replacing $P$ by $P_N$ can fail
both at the level of the anomalies and at the level of the
spectrum.

Our analysis suggests several interesting directions for
future work.

\begin{itemize}

    \item Do our large $N$ conjectures admit a universal
    extension to finite $N$? In particular, can the corrections
    to the two endpoints in \eqref{eq:ln-flavor-endpoints}
    be determined entirely from intrinsic CFT data,
    independently of the charged operators whose existence
    the bounds predict?

    \item From the gravity perspective, it would be interesting
    to extend the analysis of Sec.~\ref{ssec:hdcorrection}
    to more general 5d gauged supergravities and determine
    how higher-derivative corrections modify the extremality
    region. This may provide insight into the structure of
    the leading corrections to our conjectures in the
    $1/N$ expansion.

    \item A further direction is to generalize our analysis
    to other spacetime dimensions, in particular to
    AdS$_4$/CFT$_3$, AdS$_6$/CFT$_5$, and AdS$_7$/CFT$_6$.
    To what extent can the extremality region be
    characterized in terms of intrinsic CFT data in
    these cases?

\end{itemize}

\section*{Acknowledgments}

We would like to thank Nikolay Bobev, Davide Cassani, Minseok Cho, Junho Hong, Hyojoong Kim, Nakwoo Kim, Seok Kim, Seunggyu Kim, Jehyun Lee, Ki-Hong Lee, and Jaewon Song for useful discussions.
We would also like to thank Enrico Turetta for help with the initial computational setup including the Mathematica package, and for useful discussions.
This work is supported in part by WPI Initiative, MEXT, Japan at Kavli IPMU, the University of Tokyo (SC), Basic Science Research Program through the National Research Foundation of Korea (NRF) funded by the Ministry of Education (RS-2025-02663044) (SC), and Fellowship for Fundamental Academic Fields granted by Seoul National University (BP).


\appendix

\section{Anomaly coefficients of $\BC^3/\BZ_\nu$ quiver gauge theories} \label{app:anomalycoefficients}

In this appendix we collect the data of the $\BC^3/\BZ_\n$ quiver gauge theories, the $\CN=1$ superconformal field theories dual to type IIB string theory on AdS$_5\times S^5/\BZ_\n$, that are used in the main text. These are the field content and global symmetries, the superconformal R-symmetry, and the 't~Hooft anomaly coefficients that determine the central charges $\tta$, $\ttc$ and the flavor central charges $k_{F_i}$ entering the holographic WGC bounds. We follow the conventions of \cite{Cassani:2024tvk}.

\subsection{Field content and global symmetries}

The theories arise on $N$ D3-branes probing the orbifold $\BC^3/\BZ_\n$ \cite{Douglas_1996,Kachru_1998,Lawrence_1998}, where the generator of $\BZ_\n$ acts on the coordinates $(z_1,z_2,z_3)$ of $\BC^3$ as
\begin{equation} \label{eq:orbifoldaction}
    \Theta = \mathrm{diag}\big(e^{2\pi i/\n},\, e^{2\pi i/\n},\, e^{-4\pi i/\n}\big)\,.
\end{equation}
Since $\Theta\in SU(3)\subset SU(4)_R$, the orbifold preserves $\CN=1$ supersymmetry for $\n\geq3$ (for $\n=2$ the action lies in $SU(2)$ and the supersymmetry is enhanced to $\CN=2$). For even $\n$ the theory has an additional non-anomalous baryonic $U(1)$ symmetry, which is not captured by the supergravity truncation \cite{Cassani:2024tvk}. We therefore restrict to odd $\n\geq3$, although the
anomaly coefficients below also apply to even $\n\geq4$
upon restricting to the $U(1)^3$ sector.

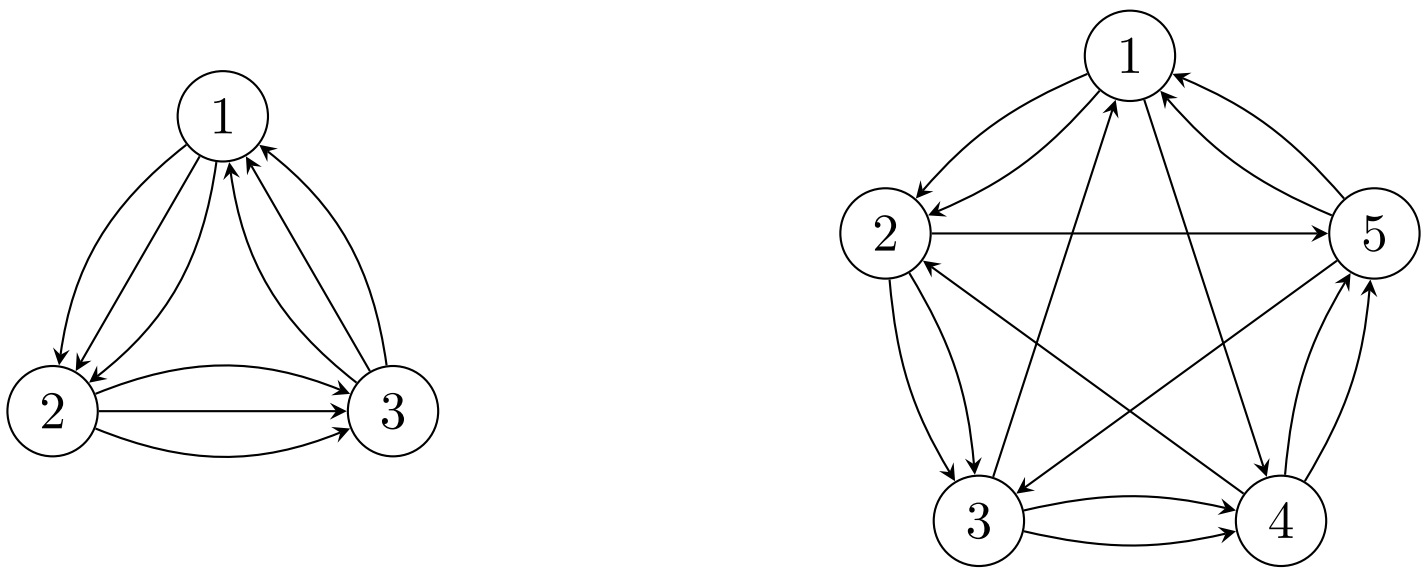
\begin{figure}[h!] \centering
\begin{tikzpicture}[>=stealth, every node/.style={circle,draw,inner sep=1pt,minimum size=17pt,font=\small}]
\begin{scope}
\foreach \i in {1,2,3} { \node (a\i) at ({90+120*(\i-1)}:1.3) {$\i$}; }
\foreach \i/\j in {1/2,2/3,3/1} {
  \draw[->] (a\i) to[bend left=22] (a\j);
  \draw[->] (a\i) -- (a\j);
  \draw[->] (a\i) to[bend right=22] (a\j);
}
\end{scope}
\begin{scope}[xshift=6cm]
\foreach \i in {1,...,5} { \node (b\i) at ({90+72*(\i-1)}:1.7) {$\i$}; }
\foreach \i/\j in {1/2,2/3,3/4,4/5,5/1} {
  \draw[->] (b\i) to[bend left=13] (b\j);
  \draw[->] (b\i) to[bend right=13] (b\j);
}
\foreach \i/\j in {3/1,4/2,5/3,1/4,2/5} { \draw[->] (b\i) -- (b\j); }
\end{scope}
\end{tikzpicture}
\caption{The $\BC^3/\BZ_\n$ quivers for $\n=3$ (left) and $\n=5$ (right). Node $\a$ denotes the gauge group $SU(N)_\a$, and an arrow from node $\a$ to node $\b$ denotes a chiral multiplet in the $(\mathbf N,\overline{\mathbf N})$ of $SU(N)_\a\times SU(N)_\b$. The doublet $\Phi_{1,2}^{(\a)}$ connects $\a$ to $\a+1$ and $\Phi_3^{(\a)}$ connects $\a+2$ to $\a$.}
\label{fig:quiver}
\end{figure}

The gauge group is $\prod_{\a=1}^{\n}SU(N)_\a$, with $\a\sim\a+\n$, and the matter consists of $3\n$ bifundamental chiral multiplets. For each node $\a$ there is a doublet $\Phi_1^{(\a)},\Phi_2^{(\a)}$ in the $(\mathbf N,\overline{\mathbf N})$ of $SU(N)_\a\times SU(N)_{\a+1}$ and a field $\Phi_3^{(\a)}$ in the $(\overline{\mathbf N},\mathbf N)$ of $SU(N)_\a\times SU(N)_{\a+2}$, see Fig.~\ref{fig:quiver}. 
There is a $U(1)^3$ abelian global symmetry, the Cartan subgroup of $SO(6)$ surviving the orbifold, consisting of the R-symmetry and two flavor symmetries.

\subsection{Charges and the superconformal R-symmetry}

We use the basis of $U(1)^3$ charges inherited from $SO(6)$, in which $\Phi_I^{(\a)}$ has charge $Q_J=\delta_{IJ}$. In this basis every $Q_I$ is an R-symmetry, since the supercharge $\CQ$ satisfies~\cite{Cassani:2024tvk}
\begin{equation} \label{eq:rI}
    [Q_I,\CQ] = -\,r_I\,\CQ\,, \quad r_I = \frac12\,, \quad I=1,2,3\,.
\end{equation}
Accordingly, the fermions in $\Phi_I^{(\a)}$ have charges $\delta_{IJ}-1/2$ and the gaugini have charge $1/2$ under all $Q_J$. A combination $F=a^IQ_I$ is a flavor symmetry, i.e.\ commutes with $\mathcal Q$, if
\begin{equation} \label{eq:flavorcondition}
    a^I r_I = \frac12\,\sum_{I=1}^3 a^I = 0\,.
\end{equation}
The superconformal R-symmetry, determined by $a$-maximization \cite{Intriligator:2003jj}, is the symmetric combination \cite{Cassani:2024tvk}
\begin{equation} \label{eq:superconformalR}
    R = \frac23\,(Q_1+Q_2+Q_3)\,,
\end{equation}
under which all chiral multiplets have charge $2/3$. For the two flavor symmetries we take
\begin{equation} \label{eq:flavourbasis}
    F_1 = Q_1-Q_2\,, \qquad F_2 = Q_1+Q_2-2Q_3\,.
\end{equation}
The charges of all fields are collected in Table~\ref{table:mattercontents}.

{\renewcommand\arraystretch{1.3}
\begin{table}[h!] \centering
\begin{tabular}{ccccccc}
\toprule
multiplet & $SU(N)^{\n}$ representation & multiplicity & $(Q_1,Q_2,Q_3)$ & $R$ & $F_1$ & $F_2$ \\
\midrule
$\Phi_1^{(\a)}$ & $(\mathbf N,\overline{\mathbf N})$ of $SU(N)_\a\times SU(N)_{\a+1}$ & $\n N^2$ & $(1,0,0)$ & $2/3$ & $1$ & $1$ \\
$\Phi_2^{(\a)}$ & $(\mathbf N,\overline{\mathbf N})$ of $SU(N)_\a\times SU(N)_{\a+1}$ & $\n N^2$ & $(0,1,0)$ & $2/3$ & $-1$ & $1$ \\
$\Phi_3^{(\a)}$ & $(\overline{\mathbf N},\mathbf N)$ of $SU(N)_\a\times SU(N)_{\a+2}$ & $\n N^2$ & $(0,0,1)$ & $2/3$ & $0$ & $-2$ \\
$V^{(\a)}$ & adjoint of $SU(N)_\a$ & $\n (N^2-1)$ & $(0,0,0)$ & $0$ & $0$ & $0$ \\
\bottomrule
\end{tabular}
\caption{Field content of the $\BC^3/\BZ_\n$ quiver theories, $\a=1,\dots,\n$ (mod $\n$), and charges of the scalars of $\Phi_I^{(\a)}$ and the gauge fields of $V^{(\a)}$ under the Cartan generators $Q_I$ of $SO(6)$, the superconformal R-symmetry \eqref{eq:superconformalR} and the flavor symmetries \eqref{eq:flavourbasis}. The multiplicity counts the components of each type of field. The fermions $\psi_I^{(\a)}$ in $\Phi_I^{(\a)}$ have charges $(Q_J,R,F_i)=\big(\delta_{IJ}-\tfrac12,\,-\tfrac13,\,F_i[\Phi_I]\big)$, and the gaugini $\l^{(\a)}$ in $V^{(\a)}$ have $(Q_J,R,F_i)=\big(\tfrac12,\,1,\,0\big)$.}
\label{table:mattercontents}
\end{table}}

\subsection{Anomaly coefficients and central charges}

The cubic and linear 't~Hooft anomaly coefficients of the charges $Q_I$,
\begin{equation} \label{eq:kdef}
    k_{IJK} = \Tr\,Q_IQ_JQ_K\,, \qquad k_I = \Tr\, Q_I\,,
\end{equation}
with the traces over the Weyl fermions of Table~\ref{table:mattercontents}, are \cite{Cassani:2024tvk}
\begin{equation} \label{eq:kIJK}
    k_{IJK} = \frac{\n N^2}{2}\,|\epsilon_{IJK}| - \frac{\n}{8}\,, \qquad k_I = -\frac{\n}{2}\,,
\end{equation}
for all values of the indices. The $O(N^0)$ terms are entirely due to the gaugini, since the bifundamental fields contribute with exactly $N^2$ components. For the R-symmetry \eqref{eq:superconformalR} and the flavor symmetries \eqref{eq:flavourbasis} this gives
\begin{equation} \label{eq:kR}
    k_{RRR} = \Tr\,R^3 = \frac{8}{9}\,\n N^2 - \n\,, \qquad k_R = \Tr\,R = -\n\,,
\end{equation}
and
\begin{equation} \label{eq:flavorcentralcharges}
    k_{F_1} = -3\Tr\,RF_1F_1 = 2\n N^2\,, \quad k_{F_2} = -3\Tr\,RF_2F_2 = 6\n N^2\,, \quad 
    \Tr\,RF_1F_2 = 0\,,
\end{equation}
where the flavor central charges are normalized as in \cite{Anselmi:1997am,Cho:2023koe}, such that a free chiral multiplet of unit charge has $k=1$. The central charges follow from \eqref{eq:kR} via \cite{Anselmi:1997am}
\begin{equation} \begin{aligned} \label{eq:centralcharges}
    \tta &= \frac{3}{32}\,(3k_{RRR}-k_R) = \frac{\n N^2}{4} - \frac{3\n}{16}\,, \\
    \ttc &= \frac{1}{32}\,(9k_{RRR}-5k_R) = \frac{\n N^2}{4} - \frac{\n}{8}\,,
\end{aligned} \end{equation}
so that
\begin{equation} \label{eq:cma}
    \ttc-\tta = \frac{\n}{16}\,, \qquad 3\ttc-2\tta = \frac{\n N^2}{4}\,.
\end{equation}
The value of $\ttc-\tta$ agrees with the one-loop computation in type IIB supergravity on AdS$_5\times S^5/\BZ_\n$ \cite{Ardehali:2013gra,Ardehali:2013xya}, while $3\ttc-2\tta$ receives no $1/N^2$ correction, being proportional to $\Tr(R^3-R)$ to which the gaugini do not contribute. The ratios controlling the AdS WGC bound of \cite{Nakayama:2015hga} and the modified WGC bound of \cite{Cho:2023koe} are therefore
\begin{subequations} \label{eq:WGCratios}
\begin{align}
    \frac{12\ttc}{k_{F_1}} = \frac{3}{2}\Big(1-\frac{1}{2N^2}\Big)\,, & \qquad
    \frac{12\ttc}{k_{F_2}} = \frac{1}{2}\Big(1-\frac{1}{2N^2}\Big)\,, \label{eq:c/kF} \\
    \frac{12(3\ttc-2\tta)}{k_{F_1}} = \frac{3}{2}\,, & \qquad
    \frac{12(3\ttc-2\tta)}{k_{F_2}} = \frac{1}{2}\,. \label{eq:(3c-2a)/kF}
\end{align}
\end{subequations}
Both are independent of $\n$, and the modified ratios \eqref{eq:(3c-2a)/kF} are exact in $N$. For comparison, in $\CN=4$ SYM ($\n=1$) the chiral multiplets are adjoint with multiplicity $N^2-1$, which gives $k_{IJK}=\frac{N^2-1}{2}|\epsilon_{IJK}|$, $k_I=0$, $\tta=\ttc=\frac{N^2-1}{4}$ and $k_{F_1}=2(N^2-1)$, $k_{F_2}=6(N^2-1)$, so that both ratios in \eqref{eq:WGCratios} are exactly $3/2$ and $1/2$. The $1/N^2$ correction in \eqref{eq:c/kF} is thus a feature of the orbifold theories, for which $\ttc\neq\tta$.

\section{Small-charge expansions at extremality} \label{app:expansioncoefficients}

In this appendix, we collect the small-charge expansions of the quantities in \eqref{eq:Zexpression} and \eqref{eq:Phiexpression}.
Using the parametrization \eqref{eq:parameterexpansion}, we retain terms through order $\e^2$ in both the two-derivative contribution and the correction linear in $\a$.

\subsection{Extremality bound} \label{subapp:expansion_extbound}

The two-derivative contribution of \eqref{eq:Zexpression} is common to both octants and is given by
\begin{equation}
    Z^{(0)} = 1-\e^2 \frac{\sum_{\rm cyc}c_J^2c_K^2}{2\sum_I c_I^2} + \CO(\e^3)\,,
\end{equation}
and the four-derivative corrections admit the expansions
\begin{equation}\label{eq:Zcorrection}
    Z^{(1)}_+ = \sum_{i=0}^{2}\z_{+,i}\,\e^i\,, \quad
    Z^{(1)}_- = \sum_{i=-2}^{2}\z_{-,i}\,\e^i\,.
\end{equation}

\paragraph{The $(+,+,+)$ octant}
The coefficients are
\begin{subequations}
    \begin{align}
    \z_{+,0}
    &=\frac{1}{6\sum_I c_I^2}\sum_{\rm cyc}
      \frac{c_I^2(c_J^2-c_K^2)^2}{c_J^2c_K^2}\,, \label{eq:zp0}\\
    \z_{+,1}
    &=-\frac{c_1c_2c_3}{3\sum_I c_I^2}
      \left[\sum_{\rm cyc}
      \frac{(c_I^2-c_J^2)(c_I^2-c_K^2)}{c_I^4}
      +9\z_{+,0}\right], \label{eq:zp1}\\
    \z_{+,2}
    &=\frac{1}{\sum_I c_I^2}\Biggl\{
      -3c_1c_2c_3 \z_{+,1}-2\z_{+,0}\sum_{\rm cyc}c_J^2c_K^2
      \notag\\
    &\qquad+\frac{1}{72}\sum_{\rm cyc}\biggl[
      29\frac{c_J^4c_K^4}{c_I^4}
      -16\frac{c_J^2c_K^2(c_J^2+c_K^2)}{c_I^2}
      -24c_I^4-54c_J^2c_K^2\biggr]\Biggr\}\,. \label{eq:zp2}
\end{align}
\end{subequations}

\paragraph{The $(-,+,+)$ octant}
The coefficients of the negative powers of $\e$ are
\begin{equation}
    \z_{-,-2}=\frac{4}{9\sum_I c_I^2}\,,
    \qquad
    \z_{-,-1}=-\frac{4c_1c_2c_3} {3(\sum_I c_I^2)^2}\,.
\end{equation}
The remaining coefficients are
\begin{subequations}
    \begin{align}
    \z_{-,0}
    &=\frac{1}{9\sum_I c_I^2}\biggl[
    \sum_{\rm cyc}\left((10+9\delta_{I,1})c_I^2
    +(1+4\delta_{I,1})\frac{c_J^2c_K^2}{c_I^2}\right)
    -\frac{8\sum_{\rm cyc}c_J^2c_K^2}{\sum_I c_I^2}
    +\frac{36(c_1c_2c_3)^2}{(\sum_I c_I^2)^2}\biggr]\,, \label{zm0} \\
    \z_{-,1}
    &=\frac{c_1c_2c_3}{9\sum_I c_I^2}\biggl[
    36-27\z_{-,0}
    +\frac{24\sum_{\rm cyc}c_J^2c_K^2}{(\sum_I c_I^2)^2}
    -\sum_{\rm cyc}(1+4\delta_{I,1})
    \frac{(c_I^2-c_J^2)(c_I^2-c_K^2)}{c_I^4}\biggr]\,, \label{zm1} \\
    \z_{-,2}
    &=\frac{1}{\sum_I c_I^2}\Biggl\{
    -3c_1c_2c_3 \z_{-,1}-2\z_{-,0}\sum_{\rm cyc}c_J^2c_K^2
    +\frac{1}{18}\biggl[
    \frac{33(c_1c_2c_3)^2}{\sum_I c_I^2}
    -\sum_{\rm cyc}c_J^2c_K^2
    -\frac{2(\sum_{\rm cyc}c_J^2c_K^2)^2}{(\sum_I c_I^2)^2}
    \biggr]\notag\\
    &\qquad+\frac{1}{72}\sum_{\rm cyc}\biggl[
    (14+38\delta_{I,1})c_I^4+(74+60\delta_{I,1})c_J^2c_K^2
    \notag\\
    &\qquad\qquad
    +(13+32\delta_{I,1})\frac{c_J^4c_K^4}{c_I^4}
    -4\frac{c_J^2c_K^2}{c_I^2}
    \Big((1+4\delta_{I,1})(c_J^2+c_K^2)+c_1^2\Big)
    \biggr]\Biggr\}\,.
\end{align}
\end{subequations}

\subsection{Electrostatic potentials} \label{subapp:expansion_electricpotentials}

The electrostatic potentials are obtained by differentiating the extremal mass with respect to $Q_I$ at fixed $Q_J$ and $Q_K$, as in \eqref{eq:Phiexpression}.
In practice, we perform this differentiation using the inverse Jacobian of the map from the charge parameters $q_I$ to the physical charges $Q_I^{(0)}$ along the uncorrected extremal family.
Factoring out the sign of the corresponding charge, we write
\begin{align}
    &\s_I \Phi^I_{(0)} = 1+\frac{\e^2}{2}(c_J^2+c_K^2)\,, \\
    &\s_I \Phi^I_{(1),\pm} = \sum_{i=0}^2 \varphi^I_{\pm,i}\,\e^i\,.
\end{align}
Here $(I,J,K)$ is any cyclic permutation of $(1,2,3)$, with no sum over these indices.

\paragraph{The $(+,+,+)$ octant}
The coefficients are
\begin{subequations}
    \begin{align}
    \varphi^I_{+,0}
    &=\frac13\left(1+\frac{c_J^2c_K^2}{c_I^4} - \frac{c_K^2}{c_J^2}-\frac{c_J^2}{c_K^2}\right), \\
    \varphi^I_{+,1}
    &=\frac{c_1c_2c_3}{3}\biggl[ \frac{c_J^2+c_K^2}{c_I^4}-\frac{2c_J^2c_K^2}{c_I^6}
      +(c_J^2-c_K^2)\left(\frac{1}{c_K^4}-\frac{1}{c_J^4}\right) \biggr]\,,\\
    \varphi^I_{+,2}
    &=\frac{1}{36}\Biggl\{ 24c_I^2+24\frac{c_J^2c_K^2}{c_I^2} +41\frac{c_J^4c_K^4}{c_I^6}
      \notag \\ &\qquad
      + \biggl[ 33c_J^2-26\frac{c_J^4c_K^2}{c_I^4} +2\frac{c_J^4}{c_K^2}+4\frac{c_I^2c_J^2}{c_K^2}
      -17\frac{c_I^2c_J^4}{c_K^4} + (J\leftrightarrow K) \biggr] \Biggr\}\,.
\end{align}
\end{subequations}

\paragraph{The $(-,+,+)$ octant}
The coefficients are
\begin{subequations}
    \begin{align}
    \varphi^I_{-,0}
    &=\frac19\biggl[
      -10-9\delta_{I1}+(1+4\delta_{I1})\frac{c_J^2c_K^2}{c_I^4}
      -(1+4\delta_{J1})\frac{c_K^2}{c_J^2}
      -(1+4\delta_{K1})\frac{c_J^2}{c_K^2}\biggr]\,,\\
    \varphi^I_{-,1}
    &=\frac{c_1c_2c_3}{9}\biggl[
      (1+4\delta_{I1})\left(
      \frac{c_J^2+c_K^2}{c_I^4}-\frac{2c_J^2c_K^2}{c_I^6}\right)
    +(c_J^2-c_K^2)\left(
      \frac{1+4\delta_{K1}}{c_K^4}
      -\frac{1+4\delta_{J1}}{c_J^4}\right)\biggr]\,,\\
    \varphi^I_{-,2}
    &=\frac{1}{36}\Biggl\{
      -(14+38\delta_{I1})c_I^2
      +8(1+4\delta_{I1})\frac{c_J^2c_K^2}{c_I^2}
      +(17+48\delta_{I1})\frac{c_J^4c_K^4}{c_I^6}
      \notag\\
    &\qquad+\biggl[
      (27-22\delta_{K1})c_J^2
      -(8+32\delta_{I1}+2\delta_{J1})\frac{c_J^4c_K^2}{c_I^4}
      +2\delta_{J1}\frac{c_J^4}{c_K^2}
      \notag\\
    &\qquad\qquad+4\delta_{I1}\frac{c_I^2c_J^2}{c_K^2}
      -(9+16\delta_{K1})\frac{c_I^2c_J^4}{c_K^4}
      +(J\leftrightarrow K)\biggr]\Biggr\}\,.
\end{align}
\end{subequations}

% ...


\bibliographystyle{JHEP}
\bibliography{references}

\end{document}